\documentclass[11pt, a4paper]{article}
\usepackage[a4paper]{geometry} 

\usepackage{amsmath}
\usepackage{algorithm}
\usepackage{algpseudocode}
\usepackage{mathtools}
\usepackage{amssymb}
\usepackage{bm}
\usepackage{physics}
\usepackage{booktabs}
\usepackage{multirow}
\usepackage{makecell}
\usepackage{tabularx}
\usepackage{enumitem}
\usepackage{pifont}
\usepackage{subcaption}
\usepackage{float}
\usepackage{graphicx}
\usepackage[affil-it]{authblk} 

\newcommand{\pderiv}[3]{\left(\frac{\partial #1}{\partial #2}\right)_{#3}}
\newcommand{\totalderiv}[2]{\frac{\mathrm{d} #1}{\mathrm{d} #2}}
\newcommand{\Dt}[1]{\frac{\mathrm{D} #1}{\mathrm{D}t}}

\def\ge{\geqslant}
\def\geq{\geqslant}

\title{A Thermodynamically Consistent Oscillation-Free Real Fluid Shock-Capturing Method for Transcritical and Phase-Change Multicomponent Viscous Flows}
\author[1,2]{Haotong Bai}
\author[3]{Ping Yi}
\author[2]{Wenjia Xie\thanks{Corresponding author: xiewenjia@nudt.edu.cn}}
\author[1,2]{Yixin Yang\thanks{Corresponding author: yangyixin@nudt.edu.cn}}
\author[1,2]{Mingbo Sun\thanks{Corresponding author: sunmingbo@nudt.edu.cn}}

\affil[1]{Advanced Propulsion Technology Laboratory, National University of Defense Technology, Kaifu District, Changsha, Hunan 41073, China}
\affil[2]{College of Aerospace Science and Engineering, National University of Defense Technology, Kaifu District, Changsha, Hunan 41073, China}
\affil[3]{State Key Laboratory of Ocean Engineering, Shanghai Jiao Tong University, Shanghai, 200240, China}

\date{}
\begin{document}

\maketitle
\begin{abstract}
\noindent \textbf{Abstract~~~}
Simulating viscous flows that concurrently involve discontinuities, thermodynamic transcritical and phase changes remains a long-standing challenge in compressible multiphase flow. Addressing this challenge demands eliminating spurious pressure oscillations inherent in conservative schemes while maintaining thermodynamic consistency and conservation accuracy in viscous flows. Based on the real fluid quasi-conservative concept, this paper proposes a novel Real Fluid shock-capturing method with High-resolution re-Projection (RFHP) and its consistent formulation for the multicomponent Navier--Stokes (NS) equations. Within each time step, the RFHP method additionally evolves the local tangent slope $\xi$, intercept $E_0$, and tangent point $\Pi_0$ of the internal energy--pressure isentropic curve via advection equations, combining them with end-of-step trapezoidal integration for oscillation-free pressure recovery and thermodynamic re-projection. Theoretical analysis shows that the energy conservation error introduced by the RFHP method is a third-order temporal error in smooth regions and is controlled by numerical dissipation in discontinuous regions. Without requiring high-order thermodynamic derivatives, this method has accuracy consistent with high-resolution Godunov schemes. Furthermore, incorporating transport source terms into the $E_0$ and $\Pi_0$ equations ensures thermodynamic consistency between the dissipative processes of the multicomponent NS equations and the oscillation-free pressure recovery. Numerical tests demonstrate that the RFHP method achieves accurate shock capturing, pressure equilibrium, and energy conservation in phase-change flows, enabling robust simulations of transcritical mixing, shock--droplet interactions, and phase-change jets in supersonic crossflow.
\\
\textbf{Keywords~~~}Transcritical flow, Phase transition, Two-phase flow, Pressure oscillation, Finite volume method
\end{abstract}

\section{Introduction}

It is well known that classical conservative schemes suffer from spurious pressure oscillations when simulating transcritical and phase-change real fluid flows. Owing to the strong non-linearity (even non-smoothness) of the equation of state (EoS), these oscillations often incur significant numerical errors or cause calculations to diverge \cite{Bai2026RFQC1, Ma2017}. Yet modern propulsion systems depend critically on the ability to simulate precisely such flows, including spray jets in high-pressure internal combustion engines \cite{Matheis2018,Yi2025}, cavitating flows in rocket engine turbopumps \cite{Caze2024}, and transverse jets in scramjet combustors \cite{Tang2023,Li2023a}. Elucidating the underlying flow physics and achieving reliable predictions thus require high-accuracy shock-capturing schemes for real fluids.

Generally speaking, constructing oscillation-free schemes presents a set of competing demands. On the one hand, as a shock-capturing method, such a scheme must strike a balance among oscillation suppression, conservation, real fluid modeling capability, and shock-capturing fidelity. On the other hand, within the multicomponent Navier--Stokes (NS) framework, the oscillation-free pressure evolution must remain thermodynamically consistent with viscous dissipation, heat conduction, and species diffusion. Over the past decades, extensive efforts have been devoted to balancing these objectives, producing various methods with different emphases and achieving significant progress

Pressure-based methods \cite{Karni1992,Karni1994,terashima2012,Kitamura2018} were proposed earliest, aiming to replace the conservative energy equation by evolving a pressure equation, and have been extended to adaptive conservative/non-conservative hybrid methods \cite{Karni1996,Xu2026} and enthalpy-based methods \cite{Lacaze2019}. Pressure-based methods possess an inherent oscillation-free property, can also construct pressure evolution forms consistent with the NS equations \cite{terashima2012,Kawai2015,Kitamura2018}, and ensure essentially high accuracy in smooth isentropic regions. The PB method has achieved considerable progress in simulations of transcritical turbulent flows and transcritical jets \cite{Kawai2015,Matheis2018}. However, because the pressure equation discards the conservative evolution of the energy equation, there are inherent computational errors in shock capturing \cite{Kitamura2018}. In transcritical jets, the energy conservation error of the pressure equation further manifests as temperature deviations, preventing the calculations from matching experimental results \cite{Matheis2018}. The Double Flux (DF) method proposed by Peter Ma \cite{Ma2017} has been widely applied and developed in simulations of transcritical and phase-change flows \cite{rodriguez2018,yatsuyanagi2022,Badrkhani2026}. They proposed freezing the isentropic index and nonlinear remainder of the fluid within each time step, extending the double-flux scheme suitable for ideal gases to real fluids while maintaining formal conservation. However, this method introduces flux inconsistencies at grid interfaces, causing its energy conservation error to be effectively only first-order accurate even in high-order discrete schemes. When facing phase-change flows, this method still produces large simulation errors and numerical stability issues. At the same time, since the isentropic index and nonlinear remainder frozen by the DF method do not participate in the evolution, the oscillation-free pressure obtained by the DF method within the NS equation framework is not physically consistent with the thermodynamic pressure of the NS equations. In addition, many scholars have devoted efforts to studying fully conservative schemes for real fluids \cite{fujiwara2023,Coppola2026}. These schemes can maintain energy conservation to machine precision while eliminating pressure oscillations. However, extending these methods to real flows involving discontinuities and phase changes still presents fundamental theoretical difficulties.

Inspired by the quasi-conservative method for two-phase flows \cite{Abgrall1996,Shyue1998} and Ma's DF method \cite{Ma2017}, our previous work proposed an oscillation-free Real Fluid Quasi-Conservative (RFQC) method \cite{Bai2026RFQC1}. Compared with the DF and PB methods, it exhibits better conservation and shock-capturing performance in a class of phase-change Riemann problems. Subsequently, we further elucidated the physical mechanism of the RFQC method \cite{Bai2026RFQC2}. However, the RFQC method encounters difficulties similar to those of the DF method: its energy-conservation error limits global accuracy effectively to first order, even with high-order discretizations. In certain extreme phase-change Riemann problems, this lack of conservation produces errors that do not converge with grid refinement \cite{Bai2026RFQC2}.

In summary, to address the simulation demands of modern propulsion systems, a numerical method must be developed for the multicomponent NS equations with arbitrary EoS that combines oscillation-free behavior, high-order energy conservation, shock-capturing capability, and thermodynamic consistency. Drawing on the physics-based algorithmic concept of the RFQC method of ``introducing additional thermodynamic information to recover oscillation-free pressure,'' we propose a Real Fluid shock-capturing method with High-resolution re-Projection (RFHP)  for the multicomponent NS equations. This method additionally evolves local tangent information of the internal energy--pressure isentropic curve via advection equations, and combines it with trapezoidal integration at the end of each time step to perform oscillation-free pressure recovery and thermodynamic re-projection. While eliminating pressure oscillations, it recovers the physical pressure variations in the NS equations. The local energy-conservation error is third-order in the time step, matching the convergence behavior of high-resolution Godunov methods. Moreover, the scheme is not restricted to any specific EoS, requires no high-order thermodynamic derivatives, and features a concise computational framework that adds only one advection equation and a thermodynamic re-projection to the traditional stiffened-gas five-equation model.

The remainder of this paper is organized as follows. Section 2 introduces the governing equations and thermodynamic relations for multicomponent viscous fluids under the HEM assumption. Section 3 analyzes the physical origin of pressure oscillations via projection dynamics theory and presents the physical concept of the RFHP algorithm. Section 4 details the numerical implementation and re-projection error analysis. Combined with the Peng--Robinson EoS \cite{Peng1976}, Section 5 verifies the method on a series of 1-D test cases, including phase-change Riemann problems compared against RFQC, PB, DF, and exact solutions. Section 6 simulates nitrogen--$n$-dodecane transcritical mixing, shock--droplet interaction, and a phase-change jet in a supersonic crossflow to demonstrate the accuracy and robustness of the proposed method.

\section{Governing Equations and Basic Thermodynamic Quantities}
\label{sec:NS eq}
This paper first considers the two-component one-dimensional NS equations under the Homogeneous Equilibrium Model (HEM) \cite{Brennen2005} and Vapor-Liquid Equilibrium (VLE) \cite{Yi2019} assumptions, including the conservation equations for total mass, momentum, total energy, and species mass. The form is as follows:
\begin{equation}
\begin{dcases}
\frac{\partial \rho}{\partial t} + \frac{\partial}{\partial x}(\rho u) = 0 \\
\frac{\partial (\rho u)}{\partial t} +\frac{\partial}{\partial x}(\rho u^2 + p) =  \frac{\partial \tau}{\partial x} \\
\frac{\partial (\rho e_t)}{\partial t} + \frac{\partial}{\partial x}((\rho e_t + p)u) = \frac{\partial (u\tau - q)}{\partial x}\\
\frac{\partial (\rho Y)}{\partial t} + \frac{\partial}{\partial x}(\rho u Y) = -\frac{\partial J}{\partial x}
\label{eq:NS}
\end{dcases}
\end{equation}
where $\rho$ denotes density, $u$--velocity, $p$ -- pressure, and $Y$ -- the mass fraction of the first component. $e_t$ is the specific total energy, which is related to the specific internal energy $e$ by:
\begin{equation}
    e_t = e+\frac{u^2}{2}.
\end{equation}
$J$ is the diffusive mass flux of the first component, satisfying that $J_1 = J$, $J_2 = -J$; the viscous stress $\tau$ and the total heat flux $q$ are respectively
\begin{equation}
    \tau = \frac{4}{3}\mu \frac{\partial u}{\partial x}, \qquad q = -\lambda \frac{\partial T}{\partial x} + (h_1 - h_2)J.
    \label{eq:visc_flux}
\end{equation}
Here $\mu$ is the dynamic viscosity, $\lambda$ is the thermal conductivity, and $h_1, h_2$ are the mass-based partial specific enthalpies of the two components, respectively. 

The governing system is closed by thermodynamic EoS, expressed here in general form. In terms of density $\rho$, temperature $T$, and mole fraction $z$, the EoS is given by:
\begin{equation}
    p = p(\rho, T, z).
\end{equation}\par
The caloric EoS is:
\begin{equation}
    e = e(\rho, T, z).
\end{equation}\par
Additionally, the speed of sound $c$ is also a function of $\rho, T, z$:
\begin{equation}
    c = c(\rho, T, z).
\end{equation}\par
The relation between the mass fraction and the mole fraction is:
\begin{equation}
    z = \frac{Y / M_1}{Y / M_1 + (1 - Y) / M_2}.
    \label{eq:z_y_rel}
\end{equation}
where $M_1, M_2$ are the molar masses of the two components, respectively.\par

Detailed definitions of internal energy, entropy, and speed of sound for two-component single-phase and two-phase fluids under the HEM and VLE assumptions are given in \ref{app:thermo}. Since the proposed method imposes no restrictions on the number of components or dimensionality, only the one-dimensional two-component formulation is presented here for brevity; the three-dimensional multicomponent equations are detailed in \ref{app:3D_NS_RFHP}.

\section{Numerical Pressure Oscillations and Solution}

\subsection{Projection Dynamics Theory of Finite Volume Methods}
Spurious pressure oscillations at interfaces are a classic difficulty in finite volume methods for two-phase, transcritical, and phase-change flows. Most existing studies on oscillation-free algorithms for real fluid and two-phase flows~\cite{Bai2026RFQC1,Ma2017,Xu2026,Shyue1998} have explained this phenomenon primarily through numerical analysis. However, examining pressure oscillations from a physical perspective provides deeper insight into their origin and leads more naturally to a solution.

We first consider the one-dimensional single-component Euler equations:
\begin{equation}
\begin{dcases}
\frac{\partial \rho}{\partial t} + \frac{\partial}{\partial x}(\rho u) = 0, \\
\frac{\partial (\rho u)}{\partial t} + \frac{\partial}{\partial x}(\rho u^2 + p) = 0, \\
\frac{\partial (\rho e_t)}{\partial t} + \frac{\partial}{\partial x}\bigl((\rho e_t + p)u\bigr) = 0.
\end{dcases}
\label{eq:euler}
\end{equation}
The physical interpretation of pressure oscillations traces back to the projection dynamics theory of Xu and Hu~\cite{Xukun1998}. In a Godunov-type finite volume method for Eq.~\eqref{eq:euler}, each time step consists of two stages: an evolution stage, which solves Riemann problems at cell interfaces to evaluate numerical fluxes, and a projection stage, which averages the solution within each cell back into a piecewise-constant state. Specifically, cell averaging of the conserved variables during projection carries distinct physical dynamics---irreversible mixing toward thermodynamic equilibrium, diffusion, and dissipation of kinetic energy into internal energy. Since real fluid molecules interact through intermolecular potentials, their isochoric--adiabatic mixing is inherently non-isobaric. Projection therefore forces fluid parcels in distinct thermodynamic states to equilibrium under the isochoric constraint, inducing spurious pressure oscillations~\cite{Bai2026RFQC2}.

According to projection dynamics theory~\cite{Xukun1998}, the finite volume update effectively solves equivalent governing equations with numerical diffusion and dissipation:
\begin{equation}
\begin{dcases}
\frac{\partial \rho}{\partial t} + \frac{\partial}{\partial x}(\rho u) = \epsilon \frac{\partial^2 \rho}{\partial x^2}, \\
\frac{\partial (\rho u)}{\partial t} + \frac{\partial}{\partial x}(\rho u^2 + p) = \epsilon \frac{\partial^2 (\rho u)}{\partial x^2}, \\
\frac{\partial (\rho e_t)}{\partial t} + \frac{\partial}{\partial x}\bigl((\rho e_t + p)u\bigr) = \epsilon \frac{\partial^2 (\rho e_t)}{\partial x^2},
\end{dcases}
\label{eq:euler_projection}
\end{equation}
where $\epsilon$ is the equivalent diffusion/dissipation coefficient introduced by the projection step, and $\alpha_\epsilon \in [0,1]$ is the cell fraction of one state:
\begin{equation}
\epsilon = \frac{1}{2}\alpha_\epsilon(1-\alpha_\epsilon)\frac{(\Delta x)^2}{\Delta t}.
\end{equation}

Xu and Hu~\cite{Xukun1998} analyzed one-dimensional shock oscillations based on Eq.~\eqref{eq:euler_projection}. We extend their analysis to pressure oscillations across real fluid contact discontinuities. Under spatially uniform velocity and pressure ($u = u_0$, $p = p_0$), Eq.~\eqref{eq:euler_projection} simplifies to
\begin{equation}
\Dt{\rho} = \epsilon \frac{\partial^2 \rho}{\partial x^2}, \qquad \Dt{(\rho e)} = \epsilon \frac{\partial^2 (\rho e)}{\partial x^2}.
\end{equation}

Define the partial derivatives of $p = p(\rho, \rho e)$ as $p_\rho = (\partial p / \partial \rho)_{\rho e}$ and $p_{\rho e} = (\partial p / \partial (\rho e))_{\rho}$. Taking the material derivative of pressure and substituting the two equations above gives
\begin{equation}
\Dt{p} = p_\rho \Dt{\rho} + p_{\rho e} \Dt{(\rho e)} = \epsilon \left( p_\rho \frac{\partial^2 \rho}{\partial x^2} + p_{\rho e} \frac{\partial^2 (\rho e)}{\partial x^2} \right).
\end{equation}

Since the pressure is initially uniform ($p = p_0$), its second spatial derivative vanishes:
\begin{equation}
0 = \frac{\partial^2 p}{\partial x^2} = \left( p_\rho \frac{\partial^2 \rho}{\partial x^2} + p_{\rho e} \frac{\partial^2 (\rho e)}{\partial x^2} \right) + \frac{\partial p_\rho}{\partial x}\frac{\partial \rho}{\partial x} + \frac{\partial p_{\rho e}}{\partial x}\frac{\partial (\rho e)}{\partial x}.
\end{equation}

Substituting this identity back yields the effective pressure equation solved by the finite volume method:
\begin{equation}
\Dt{p} = -\epsilon \left( \frac{\partial p_\rho}{\partial x}\frac{\partial \rho}{\partial x} + \frac{\partial p_{\rho e}}{\partial x}\frac{\partial (\rho e)}{\partial x} \right).
\label{eq:Dp_godunov}
\end{equation}

For a single-component calorically perfect gas, $p_\rho = 0$ and $p_{\rho e} = \gamma - 1$ are both constant, so their spatial derivatives vanish and pressure equilibrium is preserved. For real fluids, by contrast, $p_\rho$ and $p_{\rho e}$ vary sharply with the thermodynamic state. Across interfaces with gradients in $\rho$ and $\rho e$, the right-hand side of Eq.~\eqref{eq:Dp_godunov} is generally nonzero; this term breaks pressure equilibrium, drives spurious pressure oscillations, and can even produce negative pressures where the EoS is strongly nonlinear.

\subsection{Eliminating Pressure Oscillations Based on Additional Thermodynamic Information}

Since pressure oscillations originate from the thermodynamic equilibrium assumption implicit in the projection step of Godunov-type methods, resolving this issue physically requires two steps: first, thermodynamic equilibrium is a process that loses information; to maintain mechanical equilibrium between fluid parcels, additional thermodynamic information must be introduced within each discrete cell to recover the equilibrium pressure, i.e., $p^{n+1} = f\left(\bar{\rho}, \overline{\rho e}, \phi_1, \phi_2, \dots\right)$. Second, we must re-project the conservative variables based on this pressure so that the cell state satisfies the mechanical equilibrium condition.

\begin{figure}[h]
\centering
\includegraphics[width=0.98\textwidth]{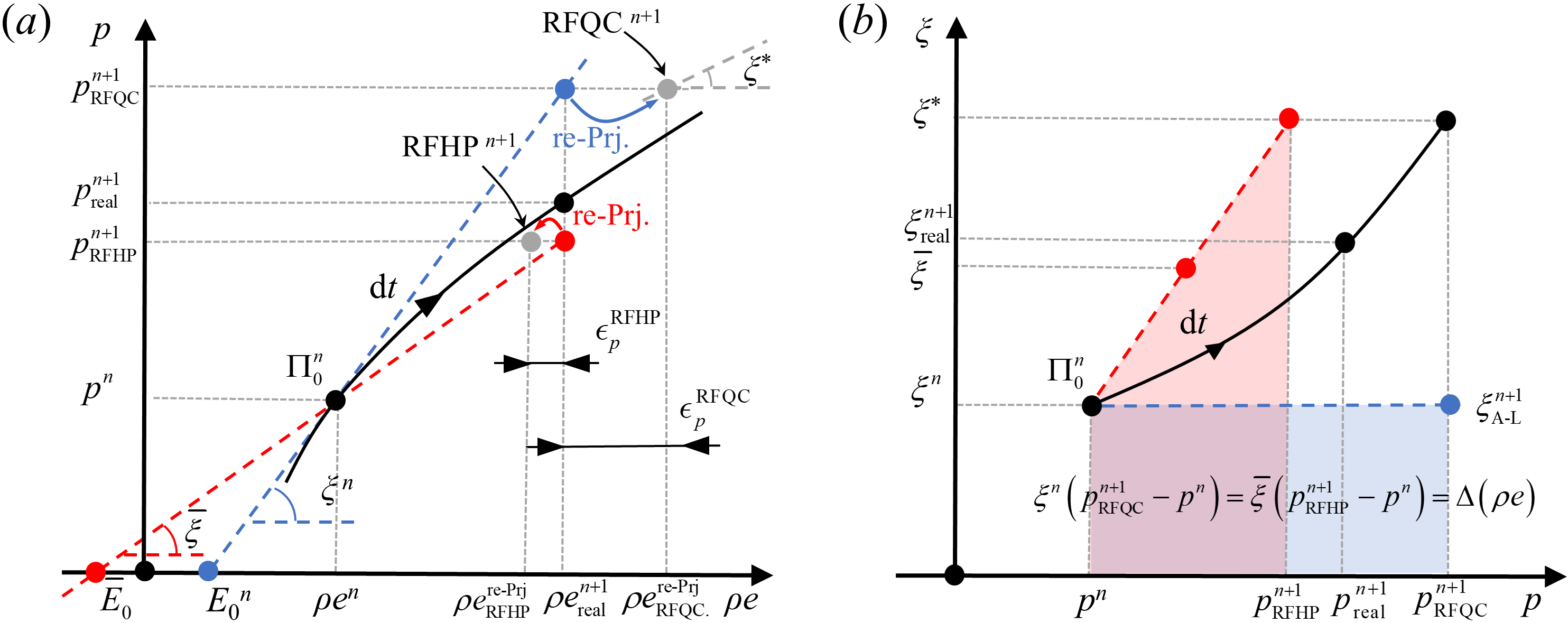}
\caption{(a) Pressure evolution; (b) Affine coefficient evolution. Diagram of the RFQC and RFHP methods on an isentropic surface.}
\label{fig1}
\end{figure}

To illustrate this, we consider the $p$--$\rho e$ and $p$--$\xi$ curves of a single fluid parcel on an isentropic surface, as shown in Fig.~\ref{fig1}. Suppose that at time $t^n$, a fluid parcel has pressure $p^n$ and internal energy $(\rho e)^n$, and after evolution it reaches pressure $p^{n+1}_\text{real}$ and internal energy $(\rho e)^{n+1}_\text{real}$ at $t^{n+1}$. Assuming we obtain the internal energy $(\rho e)^{n+1}_\text{real}$ via the Godunov method, oscillation-free pressure recovery can be reformulated as determining the real isentropic pressure $p^{n+1}_\text{real}$ at $t^{n+1}$ with sufficient information.

We first point out that the RFQC method applies precisely this physical idea to construct an oscillation-free algorithm. Specifically, consider the local affine relation for internal energy:
\begin{equation}
    \rho e = \xi p + E_0
    \label{eq:aff_1}
\end{equation}
where $\xi$ is the slope of the local tangent to the isentropic internal energy--pressure curve (the blue dashed line in Fig.~\ref{fig1}(a)), and $E_0$ is the corresponding intercept:
\begin{equation}
    \xi = \pderiv{(\rho e)}{p}{s} = \frac{e + p/\rho}{c^2} = \frac{h}{c^2}, \quad E_0 = \rho e - \xi p
    \label{eq:xi_E0_1}
\end{equation}
Within each time step, the RFQC method freezes $(\xi, E_0)$ along pathlines and evolves them via the advection equations:
\begin{equation}
    \Dt{\xi} = 0, \quad \Dt{E_0} = 0
    \label{eq:Dxi_DE0_1}
\end{equation}
It then recovers the oscillation-free pressure from the conserved variables and the evolved thermodynamic parameters:
\begin{equation}
    p^{n+1}_\text{RFQC} = \frac{\rho e^{n+1}_\text{real} - E_0}{\xi}
    \label{eq:P_xi_E0}
\end{equation}
Finally, from this recovered pressure and the EoS, the new internal energy $e = e_\text{EoS}(p, \rho)$ and affine parameters $(\xi, E_0)$ are computed for pressure recovery in the next time step; this procedure is termed thermodynamic re-projection. The discrepancy between the re-projected energy and the internal energy evolved by the conservation laws is defined as the re-projection error:
\begin{equation}
    \epsilon_p^\text{RFQC} = \overline{\rho} e_\text{EoS}(p, \rho) - \overline{\rho e} = \rho e^\text{re-Prj.}_\text{RFQC} - \rho e^{n+1}_\text{real}.
    \label{eq:epsilon}
\end{equation}
As readily seen from Fig.~\ref{fig1}, when the flow field is isentropic and the $p$--$\rho e$ curve is smooth, this error is a second-order curvature-dependent term. By introducing this controllable error, the RFQC method balances computational accuracy, shock capturing, and oscillation-free pressure recovery.

However, the pressure recovery and re-projection strategy of the RFQC method still has two fundamental limitations. First, constrained by its locally second-order energy conservation error, RFQC always exhibits globally first-order space--time accuracy, regardless of the reconstruction accuracy. Second, approximating the isentropic internal energy--pressure curve by its local tangent requires the curve to be smooth. In phase-change flows, when the fluid state crosses the liquid saturation line, the speed of sound exhibits a jump discontinuity spanning orders of magnitude. Consequently, $\xi$ and $E_0$ lose smoothness, leading to a numerical anomaly (the liquid-upwind anomaly, LUA) in certain liquid-upwind phase-change Riemann problems \cite{Bai2026RFQC2}.

To build further on the idea of the RFQC method for real fluid shock capturing, we examine the properties of the $p$--$\rho e$ curve in Fig.~\ref{fig1}. Let $\Pi_0^n = p^n$ denote the pressure at the tangent point. Clearly, the line connecting the states corresponding to the real pressure $p^{n+1}_\text{real}$ and $\Pi_0^n$ is a secant of the $p$--$\rho e$ curve. To approximate this secant, we rotate the tangent $\rho e = \xi^n p + E_0^n$ about the tangent point at $\Pi_0^n$. Let the resulting secant be:
\begin{equation}
    \rho e = \bar{\xi} p + \bar{E_0}
    \label{eq:aff_2}
\end{equation}
To obtain a more accurate equilibrium pressure, we seek the corresponding secant slope and intercept $(\bar{\xi}, \bar{E_0})$. To this end, we consider the $p$--$\xi$ curve in Fig.~\ref{fig1}(b). From $t^n$ to $t^{n+1}$, the area of the curvilinear trapezoid under the $p$--$\xi$ curve equals the internal energy increment obtained from the conservation laws. We approximate this area using the trapezoidal rule:
\begin{equation}
    \Delta(\rho e) = \int_{p^n}^{p^{n+1}} \xi\,\mathrm{d}p \approx \frac{1}{2}\left(\xi^n + \xi^*\right)\left(p^{n+1}_\text{RFHP} - \Pi_0^n\right)
    \label{eq:trap_approx}
\end{equation}
Taking the midline length of this trapezoid gives the secant slope, and requiring the rotated secant to share the tangent point $(\Pi_0^n, \rho e^n)$ with the original tangent yields the intercept:
\begin{equation}
    \bar{\xi} = \frac{1}{2}\left(\xi^n + \xi^*\right), \quad \bar{E_0} = E_0^n - \left(\bar{\xi} - \xi^n\right)\Pi_0^n
    \label{eq:xi_E0_bar_1}
\end{equation}
Since the real slope $\xi^{n+1}_\text{real}$ at $t^{n+1}$ is unknown, we first use the local tangent relation \eqref{eq:P_xi_E0} to obtain a first-order predictor pressure $p^* = p^{n+1}_\text{RFQC}$ and set $\xi^* = \xi_\text{EoS}(p^*, \rho^{n+1})$. Moreover, because $\xi$ jumps by orders of magnitude across the phase-change point, the slope in Eq.~\eqref{eq:xi_E0_bar_1} often deviates from the actual value. We therefore adopt a secant slope harmonically weighted by the smoothness of $\xi$:
\begin{equation}
    \bar{\xi} = \left(\frac{1-w^2}{\xi^n} + \frac{2w^2}{\xi^n + \xi^*}\right)^{-1}, \quad w = 1 - \left(\frac{\xi^* - \xi^n}{\xi^* + \xi^n}\right)^2.
    \label{eq:xi_bar_w}
\end{equation}

Substituting $(\bar{\xi}, \bar{E_0})$ into the secant equation $\rho e^{n+1}_\text{real} = \bar{\xi} p^{n+1}_\text{RFHP} + \bar{E_0}$ and combining the result with Eq.~\eqref{eq:P_xi_E0}, we obtain a higher-resolution mechanical equilibrium pressure:
\begin{equation}
    p^{n+1}_\text{RFHP} = \frac{\rho e^{n+1}_\text{real} - \bar{E_0}}{\bar{\xi}} = \Pi_0^n + \left(1 - w^2\frac{\xi^* - \xi^n}{\xi^* + \xi^n}\right)\left(p^* - \Pi_0^n\right).
    \label{eq:P_RFHP}
\end{equation}

Consistent with the formulation of $(\xi, E_0)$ in Eq.~\eqref{eq:Dxi_DE0_1}, we evolve $\Pi_0$ via the same advection form to retain the tangent-point information of the fluid parcel along pathlines:
\begin{equation}
    \Dt{\Pi_0} = 0
    \label{eq:Dpi0}
\end{equation}
Evidently, across an isobaric contact discontinuity, $\Pi_0 = p^* = \text{const}$ holds identically, so Eq.~\eqref{eq:P_RFHP} naturally satisfies the oscillation-free pressure condition. Subsequently, we employ the recovered pressure $p^{n+1}_\text{RFHP}$ and density $\rho^{n+1}$ together with the EoS to perform thermodynamic re-projection, yielding the corresponding re-projection error:
\begin{equation}
    \epsilon_p^\text{RFHP} = \overline{\rho} e_\text{EoS}(p^{n+1}_\text{RFHP}, \rho^{n+1}) - \overline{\rho e} = \rho e^\text{re-Prj.}_\text{RFHP} - \rho e^{n+1}_\text{real}
    \label{eq:epsilon_RFHP}
\end{equation}
As seen from Fig.~\ref{fig1}, since the trapezoidal secant follows the real isentropic curve more closely than the local tangent, the recovered pressure $p^{n+1}_\text{RFHP}$ is closer to $p^{n+1}_\text{real}$, and the corresponding re-projection error $\epsilon_p^\text{RFHP}$ is significantly reduced. A detailed analysis of this re-projection error will be presented in the next section.

\subsection{Thermodynamic Consistency in the NS Equations}
\label{sec:ns_consistency}

As mentioned previously, isochoric--adiabatic mixing of real fluids is non-isobaric, whereas fluid parcels governed by the NS equations naturally undergo heat and mass exchange. Therefore, an oscillation-free real fluid method must not only eliminate pressure oscillations in the Euler equations, but also recover the natural pressure variations under the NS equations.

Since viscous dissipation, heat conduction, and species diffusion enter the evolution of the conserved internal energy $\rho e$ in the NS equations, the transport equations for the thermodynamic variables $(\xi, E_0, \Pi_0)$ must remain consistent with the real pressure evolution during pressure recovery. From the one-dimensional multicomponent real fluid NS equations \eqref{eq:NS}, algebraic manipulation yields the internal energy evolution equation:
\begin{equation}
    \Dt{(\rho e)} = -(\rho e + p)\frac{\partial u}{\partial x} + Q_d,
    \label{eq:int_eng_ns}
\end{equation}
where $Q_d$ is the internal energy heating rate due to viscous dissipation, heat conduction, and enthalpy transport by species diffusion:
\begin{equation}
    Q_d = \frac{\partial (u\tau - q)}{\partial x} - u\frac{\partial \tau}{\partial x} = \tau\frac{\partial u}{\partial x} - \frac{\partial q}{\partial x}.
    \label{eq:Qd_def}
\end{equation}
Correspondingly, the pressure evolution equation for multicomponent real fluids \cite{Matheis2018} is:
\begin{equation}
    \Dt{p} + \rho c^2 \frac{\partial u}{\partial x} = \Gamma\left(Q_d + \pderiv{e}{Y}{\rho,p}\frac{\partial J}{\partial x}\right) = R_p,
    \label{eq:Dp_ns}
\end{equation}
where $\Gamma = (\partial p / \partial e)_{\rho,Y} / \rho$ is the thermodynamic Grüneisen coefficient, and the source term $R_p$ on the right-hand side of Eq.~\eqref{eq:Dp_ns} represents the pressure change induced in a fluid parcel by dissipation and diffusion.

Taking the material derivative of the affine internal energy relation $\rho e = \xi p + E_0$ and substituting Eqs.~\eqref{eq:int_eng_ns} and \eqref{eq:Dp_ns} together with the definition of $\xi$ in Eq.~\eqref{eq:xi_E0_1}, we obtain the evolution equation for the affine parameters:
\begin{equation}
    p\Dt{\xi} + \Dt{E_0} = Q_d - \xi R_p.
    \label{eq:xi_E0_ns_raw}
\end{equation}

Freezing the tangent slope $\xi$ along streamlines and shifting the tangent-point pressure $\Pi_0$ according to the non-isentropic pressure source term $R_p$ yields the transport equations for the thermodynamic parameters $(\xi, E_0, \Pi_0)$ under the NS equations:

\begin{equation}
    \Dt{\xi} = 0, \quad \Dt{E_0} = Q_d - \xi R_p, \quad \Dt{\Pi_0} = R_p
    \label{eq:Dxi_DE0_DPi_ns}
\end{equation}

It is worth noting that these source terms take a form closely resembling that in oscillation-free methods for the stiffened-gas EoS within the NS framework. However, because $\xi = 1/\Gamma$ holds for stiffened gases, the internal energy heating term $Q_d$ cancels out in the $E_0$ source term, whereas this effect is retained for real fluids.

\section{Real Fluid Shock-Capturing Method with High-Resolution Re-Projection}

\subsection{Governing Equations and Numerical Implementation of the RFHP Method}
In summary, the proposed Real Fluid shock-capturing method with High-resolution re-Projection consists of the multicomponent NS equations and three advection equations for the thermodynamic parameters:
\begin{equation}
\begin{dcases}
\frac{\partial \rho}{\partial t} + \frac{\partial}{\partial x}(\rho u) = 0 \\
\frac{\partial (\rho u)}{\partial t} +\frac{\partial}{\partial x}(\rho u^2 + p) =  \frac{\partial \tau}{\partial x} \\
\frac{\partial (\rho e_t)}{\partial t} + \frac{\partial}{\partial x}((\rho e_t + p)u) = \frac{\partial (u\tau - q)}{\partial x}\\
\frac{\partial (\rho Y)}{\partial t} + \frac{\partial}{\partial x}(\rho u Y) = -\frac{\partial J}{\partial x}\\
\frac{\partial \xi}{\partial t} + u \frac{\partial \xi}{\partial x} = 0 \\
\frac{\partial E_0}{\partial t} + u \frac{\partial E_0}{\partial x} = Q_d - \xi R_p \\
\frac{\partial \Pi_0}{\partial t} + u \frac{\partial \Pi_0}{\partial x} = R_p
\end{dcases}
\end{equation}
where the thermodynamic parameters are
\begin{equation}
    \xi = \frac{e + p/\rho}{c^2}, \quad E_0 = \rho e - \xi p
    \label{eq:xi_E0_2}
\end{equation}
and the associated source terms are
\begin{equation}
Q_d = \tau\frac{\partial u}{\partial x} - \frac{\partial q}{\partial x},
\quad R_p = \Gamma\left(Q_d + \pderiv{e}{Y}{\rho,p}\frac{\partial J}{\partial x}\right)
\end{equation}

Defining the conservative variables $\boldsymbol{U} = (\rho,\, \rho u,\, \rho e_t,\, \rho Y)^T$, fluxes $\boldsymbol{F} = (\rho u,\, \rho u^2 + p,\, (\rho e_t + p)u,\, \rho u Y)^T$, primitive variables $\boldsymbol{W} = (\rho,\, u,\, p,\, Y)^T$, thermodynamic variables $\boldsymbol{\Phi} = (\xi,\, E_0,\, \Pi_0)^T$, viscous fluxes $\boldsymbol{F_v} = (0,\, \tau,\, u\tau - q,\, -J)^T$, and source terms $\boldsymbol{\Phi_v} = (0,\, Q_d - \xi R_p,\, R_p)^T$ for the thermodynamic variables, we can write the system compactly as:
\begin{equation}
\begin{dcases}
\frac{\partial \boldsymbol{U}}{\partial t} + \frac{\partial \boldsymbol{F}}{\partial x} = \frac{\partial \boldsymbol{F_v}}{\partial x} \\
\frac{\partial \boldsymbol{\Phi}}{\partial t} + u \frac{\partial \boldsymbol{\Phi}}{\partial x} = \boldsymbol{\Phi_v}
\label{eq:RFHP_NS}
\end{dcases}
\end{equation}

In particular, for the Euler equations, the RFHP system reduces to:
\begin{equation}
\begin{dcases}
\frac{\partial \boldsymbol{U}}{\partial t} + \frac{\partial \boldsymbol{F}}{\partial x} = 0 \\
\frac{\partial \boldsymbol{\Phi}}{\partial t} + u \frac{\partial \boldsymbol{\Phi}}{\partial x} = 0
\label{eq:RFHP_euler}
\end{dcases}
\end{equation}

The computational procedure advances as follows:

\begin{itemize}
    \item \textbf{1. Initialization:} At $t^0$, given the primitive variables $\boldsymbol{W}^0$, compute the internal energy and sound speed ($e^0, c^0$) via the EoS, and assemble the conservative variables $\boldsymbol{U}^0$ and fluxes $\boldsymbol{F}^0$. Set $\Pi_0 = p^0$ and compute $\xi$ and $E_0$ via Eq.~\eqref{eq:xi_E0_2} to obtain the thermodynamic variables $\boldsymbol{\Phi}^0$ and source terms $\boldsymbol{\Phi_v}^0$.

    \item \textbf{2. Reconstruction and Evolution:} At $t^n$, apply first-order or high-order reconstruction to the primitive variables $\boldsymbol{W}^n$ and thermodynamic variables $\boldsymbol{\Phi}^n$, and compute the fluxes $\boldsymbol{F}^n$; evaluate $\boldsymbol{F_v}^n$ and $\boldsymbol{\Phi_v}^n$ from $\boldsymbol{W}^n$ via the EoS. Evolve the conservative system via the Godunov method to obtain the intermediate conservative variables $\boldsymbol{U}^{n+1}_\text{cons}$ at $t^{n+1}$, and evolve the advection equations to obtain the intermediate thermodynamic variables $\boldsymbol{\Phi}^{n+1}_\text{adv}$.

    \item \textbf{3. Temporary Pressure Recovery:} From the evolved conservative variables $\boldsymbol{U}^{n+1}_\text{cons}$ and thermodynamic variables $\boldsymbol{\Phi}^{n+1}_\text{adv}$, recover the predictor pressure $p^*$ via Eq.~\eqref{eq:P_xi_E0}, yielding the temporary primitive variables $\boldsymbol{W}^{*,n+1} = (\rho^{n+1},\, u^{n+1},\, p^*,\, Y^{n+1})^T$. If multiple sub-steps are taken within a time step, repeat Steps 2 and 3.

    \item \textbf{4. High-Resolution Pressure Recovery:} From $\boldsymbol{W}^{*,n+1}$ and the EoS, compute $(e^*, c^*)$ and then the predictor slope $\xi^*$ via Eq.~\eqref{eq:xi_E0_2}. Combining $\xi^*$ and $\boldsymbol{W}^{*,n+1}$ with Eq.~\eqref{eq:P_RFHP}, obtain $p^{n+1}$ and assemble the primitive variables $\boldsymbol{W}^{n+1} = (\rho^{n+1},\, u^{n+1},\, p^{n+1},\, Y^{n+1})^T$.

    \item \textbf{5. Thermodynamic Re-projection:} From the primitive variables $\boldsymbol{W}^{n+1}$, compute the internal energy and sound speed ($e^{n+1}, c^{n+1}$) strictly via the thermodynamic EoS, and re-assemble the conservative variables $\boldsymbol{U}^{n+1}$ at $t^{n+1}$. Set $\Pi_0^{n+1} = p^{n+1}$ and compute $\xi^{n+1}$ and $E_0^{n+1}$ via Eq.~\eqref{eq:xi_E0_2} to update the thermodynamic variables $\boldsymbol{\Phi}^{n+1}$ for the next time step.

    \item \textbf{6. Time Stepping:} After re-projection, proceed to reconstruction and evolution at $t^{n+1}$ until the target simulation time is reached.
\end{itemize}

\begin{algorithm}[htbp]
\small
\caption{Real Fluid shock-capturing method with High-Resolution Re-Projection}
\label{alg:RFHP_scheme}
\begin{algorithmic}[1]
\Require Initial $\boldsymbol{W}^0$, $T_{\text{end}}$, CFL. \textbf{Ensure} $\boldsymbol{W}$ at $T_{\text{end}}$.
\State \textbf{Init:} Compute $(e^0, c^0)$ from $\boldsymbol{W}^0$ via Real fluid EoS; assemble $\boldsymbol{U}^0, \boldsymbol{F}^0$. Set $\Pi_0 = p^0$, compute $\xi, E_0$ via Eq.~\eqref{eq:xi_E0_2} to obtain $\boldsymbol{\Phi}^0$ and source term $\boldsymbol{\Phi_v}^0$.

\While{$t < T_{\text{end}}$}
    \State Calculate $\Delta t$ based on the CFL condition.

    \For{each sub-step (if multi-stage time integration)}
        \State \textbf{1. Reconstruction and Evolution}:
        \State Reconstruct $\boldsymbol{W}, \boldsymbol{\Phi}$ and compute $\boldsymbol{F}$ from $(\boldsymbol{W}^n, \boldsymbol{\Phi}^n)$ (or $(\boldsymbol{W}^*, \boldsymbol{\Phi}_{\text{adv}})$ in sub-steps).
        \State Compute $\boldsymbol{F_v}, \boldsymbol{\Phi_v}$ from $\boldsymbol{W}^n$ (or $\boldsymbol{W}^*$) via Real fluid EoS.

        \State Evolve $\boldsymbol{U}$ to $\boldsymbol{U}^{n+1}_{\text{cons}}$ (with $\boldsymbol{F}^n, \boldsymbol{F_v}^n$) and $\boldsymbol{\Phi}$ to $\boldsymbol{\Phi}^{n+1}_{\text{adv}}$ (with $\boldsymbol{\Phi_v}^n$).

        \State \textbf{2. Temporary Pressure Recovery}:
        \State Recover temporary pressure $p^*$ from $(\boldsymbol{U}^{n+1}_{\text{cons}}, \boldsymbol{\Phi}^{n+1}_{\text{adv}})$ via Eq.~\eqref{eq:P_xi_E0}.
        \State Assemble temporary primitive variables: $\boldsymbol{W}^{*,n+1} \gets (\rho^{n+1}, u^{n+1}, p^*, Y^{n+1})^T$.
    \EndFor

    \State \textbf{3. High-Resolution Pressure Recovery}:
    \State Compute $(e^*, c^*)$ from $\boldsymbol{W}^{*,n+1}$ via Real fluid EoS, and predictor slope $\xi^*$ via Eq.~\eqref{eq:xi_E0_2}.
    \State Compute $p^{n+1}$ from $(\xi^*,\boldsymbol{U}^{n+1}_{\text{cons}},\boldsymbol{\Phi}^{n+1}_\text{adv} )$ via Eq.~\eqref{eq:P_RFHP}; re-assemble $\boldsymbol{W}^{n+1}$ with $p^{n+1}$.

    \State \textbf{4. Thermodynamic Re-projection}: \Comment{Ensure thermodynamic consistency}
    \State Compute $(e^{n+1}, c^{n+1})$ from $\boldsymbol{W}^{n+1}$ via Real fluid EoS.
    \State Re-assemble $\boldsymbol{U}^{n+1}$ with $(\rho e_t)^{n+1} \gets \rho^{n+1} e^{n+1} + \frac{1}{2}\rho^{n+1} (u^{n+1})^2$.
    \State Set $\Pi_0^{n+1} = p^{n+1}$; compute $\xi^{n+1}, E_0^{n+1}$ via Eq.~\eqref{eq:xi_E0_2} to assemble $\boldsymbol{\Phi}^{n+1}$.

    \State $t \gets t + \Delta t$
\EndWhile
\end{algorithmic}
\end{algorithm}

It is particularly important to note that within each time step (i.e., during the evolution and temporary pressure recovery stages), the computational procedure of the RFHP method is identical to that of Shyue's traditional stiffened-gas method or the RFQC method; the only difference lies in the final high-resolution pressure recovery and re-projection. Compared to RFQC, RFHP makes only one additional EoS call for property evaluation in the final pressure recovery step (two more than Shyue's method), without computing high-order thermodynamic derivatives (which are extremely complex for two-phase multicomponent systems). In the subsequent analysis, we will demonstrate that this single extra EoS call significantly improves the accuracy and robustness of RFHP relative to RFQC. The above algorithm is summarized in Algorithm \ref{alg:RFHP_scheme}.

Moreover, evaluating the source terms $Q_d$ and $R_p$ for the thermodynamic variables does not require recomputing the viscous/diffusive fluxes at each sub-step; only one additional evaluation of the thermodynamic Grüneisen coefficient $\Gamma = (\partial p / \partial e)_{\rho,Y} / \rho$ and the internal energy--species derivative $(\partial e / \partial Y)_{\rho,p}$ via the EoS is needed. With $F_x^k$ denoting the $k$-th component of the viscous/diffusive flux derivative $\partial \boldsymbol{F_v}/\partial x$, we readily obtain:
\begin{equation}
    Q_d = F_x^3 - u F_x^2, \quad
    R_p = \Gamma\left(F_x^3 - u F_x^2 - \pderiv{e}{Y}{p,\rho} F_x^4\right)
\end{equation}

\subsection{Re-Projection Error Analysis}
\label{sec:reproj_error}

In contrast to fully conservative finite volume schemes, the RFHP method must recalculate the internal energy $(\rho e)^{n+1}$ from the primitive variables $\boldsymbol{W}^{n+1}$ via the EoS during the re-projection stage. While re-projection is essential for eliminating pressure oscillations, it also introduces an energy conservation error. In this section, we analyze the properties of this error in detail. For clarity, we perform the derivation for the single-component Euler equations assuming a smooth thermodynamic state; the discussion is analogous for the multicomponent NS equations. Denoting $\rho e = \psi(p,s)$ and $\xi = \psi_p$, we define the re-projection error $\epsilon_p$ as:
\begin{equation}
    \epsilon_p = \psi^{n+1} - \psi^{n+1}_\text{cons}
    \label{eq:error1}
\end{equation}

By the definition of pressure recovery in the RFHP method, the linearly predicted temporary pressure $p^*$, the end-of-step pressure $p^{n+1}$, and the internal energy $\psi^{n+1}_\text{cons}$ satisfy the local tangent relation \eqref{eq:aff_1} and the secant relation \eqref{eq:aff_2}, respectively:
\begin{equation}
    \psi^{n+1}_\text{cons}
    = p^*\xi^{n+1}_\text{adv} + E^{n+1}_{0,\text{adv}}
    = p^{n+1}\bar{\xi} + \bar{E}_0
    \label{eq:aff_3}
\end{equation}
Following the finite volume update rules in this section, we rewrite the definitions of $\bar{\xi}$ and $\bar{E_0}$ in Eq.~\eqref{eq:xi_E0_bar_1} as:
\begin{equation}
    \bar{\xi} = \frac{1}{2}\left(\xi^{n+1}_\text{adv} + \xi^*\right), \quad \bar{E_0} = E^{n+1}_{0,\text{adv}} - \left(\bar{\xi} - \xi^{n+1}_\text{adv}\right)\Pi^{n+1}_{0,\text{adv}}
    \label{eq:xi_E0_bar_2}
\end{equation}
where $\xi^* = \xi_\text{EoS}(p^*, \rho^{n+1})$. Substituting Eq.~\eqref{eq:xi_E0_bar_2} into the internal energy--pressure relation \eqref{eq:aff_3} yields:
\begin{equation}
    \psi^{n+1}_\text{cons} = \left(\xi^{n+1}_\text{adv}\Pi^{n+1}_{0,\text{adv}} + E^{n+1}_{0,\text{adv}}\right) + \frac{1}{2}\left(\xi^{n+1}_\text{adv} + \xi^*\right)\left(p^{n+1} - \Pi^{n+1}_{0,\text{adv}}\right).
    \label{eq:psi_cons_1}
\end{equation}

When a $q$th-order finite volume spatial discretization and an $r$th-order time integration scheme are employed for the advection equations of $\boldsymbol{\Phi}^n = (\xi^n,\, E_0^n,\, \Pi_0^n)^T$, the single-step truncation error comprises both a spatial term $O(\Delta t\,\Delta x^q)$ and a temporal term $O(\Delta t^{r+1})$:
\begin{equation}
    \boldsymbol{\Phi}^{n+1}_\text{adv} = \boldsymbol{\Phi}^n + O(\Delta t \Delta x^q) + O(\Delta t^{r+1}),
\label{eq:adv_order}
\end{equation}

Let $\Delta p = p^{n+1} - p^n$ and $\Delta s = s^{n+1} - s^n$. Substituting Eq.~\eqref{eq:adv_order} together with the closure relations at $t^n$ ($\xi^n p^n + E_0^n = (\rho e)^n$ and $p^n = \Pi_0^n$) into Eq.~\eqref{eq:psi_cons_1} and absorbing higher-order space--time error terms leads to:
\begin{equation}
    \psi^{n+1}_\text{cons} = (\rho e)^n + \frac{1}{2}\left(\xi^n + \xi^*\right)\Delta p + O(\Delta t \Delta x^q) + O(\Delta t^{r+1}).
    \label{eq:psi_cons_2}
\end{equation}

By the smoothness of the thermodynamic state, we have  $\xi^* - \xi^{n+1}_\text{adv} = O(\Delta t)$ and $p^{n+1} - \Pi^{n+1}_\text{adv} = O(\Delta t)$; consequently, the difference between the temporary and corrected pressures is of second order in $\Delta t$:
\begin{equation}
    p^* - p^{n+1} = \frac{\xi^* - \xi^{n+1}_\text{adv}}{2\xi^{n+1}_\text{adv}}\left(p^{n+1} - \Pi^{n+1}_{0,\text{adv}}\right) = O(\Delta t^2).
    \label{eq:p_star_diff}
\end{equation}
Meanwhile, the states $(\rho^{n+1}, p^*)$ and $(\rho^{n+1}, p^{n+1})$ share the same density, so the entropy difference between them is likewise of second order:

\begin{equation}
    s^* - s^{n+1} = \pderiv{s}{p}{\rho}(p^* - p^{n+1}) + O(\Delta t^4) = O(\Delta t^2).
    \label{eq:s_star_diff}
\end{equation}
Thus $p^* - p^n = \Delta p + O(\Delta t^2)$ and $s^* - s^n = \Delta s + O(\Delta t^2)$. Performing a Taylor expansion of $\xi^* = \psi_p(p^*, s^*)$ at $(p^n, s^n)$ yields:
\begin{equation}
    \xi^* = \psi_p^n + \psi_{pp}^n \Delta p + \psi_{ps}^n \Delta s + O(\Delta t^2).
    \label{eq:xi_star_taylor}
\end{equation}
Substituting Eq.~\eqref{eq:xi_star_taylor} into Eq.~\eqref{eq:psi_cons_2} gives:
\begin{equation}
    \psi^{n+1}_\text{cons} = \psi^n + \psi_p^n \Delta p + \frac{1}{2}\psi_{pp}^n (\Delta p)^2 + \frac{1}{2}\psi_{ps}^n \Delta p\,\Delta s + O(\Delta t^3) + O(\Delta t \Delta x^q) + O(\Delta t^{r+1}).
    \label{eq:psi_temp_expanded}
\end{equation}

On the other hand, performing a Taylor expansion of the real fluid volumetric internal energy $\psi^{n+1} = \psi(p^{n+1}, s^{n+1})$ at $(p^n, s^n)$ gives:
\begin{equation}
    \psi^{n+1} = \psi^n + \psi_p^n \Delta p + \psi_s^n \Delta s + \frac{1}{2}\psi_{pp}^n (\Delta p)^2 + \psi_{ps}^n \Delta p\,\Delta s + \frac{1}{2}\psi_{ss}^n (\Delta s)^2 + O(\|\Delta\|^3).
    \label{eq:psi_real_taylor}
\end{equation}
Subtracting Eq.~\eqref{eq:psi_temp_expanded} from Eq.~\eqref{eq:psi_real_taylor}, the second-order isentropic curvature term $\psi_{pp}^n (\Delta p)^2$ cancels out, yielding:
\begin{equation}
    \epsilon_p = \psi_s^n \Delta s + \frac{1}{2}\psi_{ps}^n \Delta p\Delta s + \frac{1}{2}\psi_{ss}^n (\Delta s)^2 + O(\Delta t^3) + O(\Delta t \Delta x^q) + O(\Delta t^{r+1}).
    \label{eq:error2}
\end{equation}
Eq.~\eqref{eq:error2} shows that the re-projection error is primarily controlled by the first-order term $\psi_s^n \Delta s$ induced by non-physical entropy variations. Accordingly, we summarize the error behavior across different flow regions and discretization orders:
\begin{itemize}
\item \textbf{Isentropic regions}: In theoretically isentropic regions, the actual numerical entropy change depends on the spatial reconstruction order, satisfying $\Delta s = O(\Delta t \Delta x^q)$. When the spatial order $q \geq 2$ and the temporal order $r \geq 2$, we have:
\begin{equation}
    \epsilon_p = O(\Delta t^3), \quad q \geq 2 \, \text{and} \, r \geq 2
\end{equation}
In this case, the energy conservation error is locally third-order and globally second-order. Otherwise, if either the spatial or temporal discretization is lower than second order, or if the thermodynamic state is non-smooth, we obtain:
\begin{equation}
    \epsilon_p = O(\Delta t^2), \quad q = 1 \, \text{or} \, r = 1
\end{equation}
\item \textbf{Non-isentropic regions}: In the presence of shocks or low-order numerical dissipation, the re-projection error is dominated by the first-order entropy term:
\begin{equation}
    \epsilon_p = \psi_s^n \Delta s.
\end{equation}
\end{itemize}

In summary, when integrated over the entire domain, the energy conservation error introduced by the RFHP method can remain of the same order as the inherent error of high-resolution second-order  Godunov-type shock-capturing schemes. Compared with the DF and RFQC methods, RFHP achieves higher-order energy conservation without modifying the energy flux or introducing high-order thermodynamic derivatives. We will further verify this conclusion in the numerical tests below.

\section{One-Dimensional Numerical Verification}
In this section, we verify the RFHP method through a series of one-dimensional test cases. First, we simulate isobaric density wave advection of a $n$-dodecane--nitrogen mixture by solving the multicomponent Euler and NS equations, respectively, to verify the pressure-equilibrium property and the convergence of the energy conservation error. Subsequently, we consider a smooth supercritical isentropic wave of $n$-dodecane governed by the Euler equations and compare the results against the RFQC scheme to evaluate the energy conservation error and dissipation properties of RFHP. We then solve a series of flash evaporation Riemann problems (FeRP) and a subcritical impinging Riemann problem (SIRP) for $n$-dodecane within the Euler framework, further validating the accuracy of RFHP against exact solutions and the PB, DF, and RFQC methods. The exact solutions for these Riemann problems are computed via the algorithm proposed in our previous work \cite{Bai2026FeRP}.

We adopt the P-R EoS throughout this section and compute the internal energy via analytical integration, as detailed in \ref{app:PR_EOS}. The thermodynamic parameters of $n$-dodecane and nitrogen are given in \ref{app:dodecane}, and fugacity equilibrium and saturation properties based on the P-R EoS are calculated following Refs.~\cite{Yi2019,Zhang2024,Bai2026FeRP}. For the NS equations, we compute viscosity and thermal conductivity with the real fluid model of Chung et al.~\cite{Chung1988}, and the diffusion coefficient with the model of Fuller et al.~\cite{Fuller1966} incorporating the high-pressure correction of Takahashi~\cite{Takahashi1974}.

For the numerical implementation, every tested method employs the HLLC Riemann solver. The detailed discretization of RFHP is provided in \ref{app:Discrete}, while the RFQC, DF, and PB methods follow the discretizations in Refs.~\cite{Bai2026RFQC1}, \cite{Ma2017}, and \cite{Kitamura2018}, respectively. Viscosity, heat conduction, and diffusion are all discretized with second-order central differences. For both the supercritical $n$-dodecane--nitrogen smooth density wave and the supercritical $n$-dodecane smooth isentropic wave cases, we advance the solution in time using the second-order Runge--Kutta scheme \cite{Shu1988} and perform spatial reconstruction via MUSCL characteristic reconstruction of the primitive variables with the minmod limiter \cite{vanLeer1979, Sweby1984}. All test cases are summarized in Table~\ref{tab:test_cases}. It is worth noting that, to ensure the oscillation-free property, spatial reconstruction must be applied simultaneously to the primitive variables $(\rho, u, p)$ and the thermodynamic parameters $(\xi, E_0, \Pi_0)$, rather than to the conservative variables. This is consistent with Shyue's original model, and a detailed analysis can be found in Ref.~\cite{Johnsen2006}.

\begin{table}[htbp]
\centering
\caption{Summary of 1-D Numerical Test Cases}
\label{tab:test_cases}
\small
\setlength{\tabcolsep}{4pt}
\renewcommand{\tabularxcolumn}[1]{m{#1}}
\begin{tabularx}{\linewidth}{
  >{\centering\arraybackslash\hsize=1.00\hsize}X
  >{\centering\arraybackslash\hsize=1.00\hsize}X
  >{\centering\arraybackslash\hsize=1.00\hsize}X
  >{\centering\arraybackslash\hsize=1.00\hsize}X
}
\toprule
Case & Equations & Discretization & Methods compared \\
\midrule
Isobaric density wave & Multicomponent N-S, Euler & 2nd-order space-time & RFHP \\
\addlinespace[4pt]
Isentropic density wave & \multirow{3}{=}{\centering Single-component Euler} & 2nd-order space-time & RFHP, RFQC, Exact \\
\addlinespace[4pt]
FeRPs & & \multirow{2}{=}{\centering 1st-order Godunov} & \multirow{2}{=}{\centering RFHP, RFQC, PB, DF, Exact} \\
SIRP  & & & \\
\bottomrule
\end{tabularx}
\end{table}

\subsection{Isobaric Density Wave Test}

To evaluate the actual convergence behavior of the energy conservation error of the RFHP scheme, we design an isobaric density wave case for an $n$-dodecane--nitrogen mixture at supercritical pressure. The mass fraction of n-dodecane is $Y_\mathrm{C_{12}} = 0.99$, initial pressure is uniform at $p_0 = 10~\mathrm{MPa}$, and the initial density profile is prescribed as a large-amplitude sinusoidal perturbation:
\begin{equation}
\rho(x) = \rho_0 + \Delta\rho \sin\left(\frac{2\pi x}{L}\right),
\label{eq:rho_wave}
\end{equation}
where $\rho_0 = 400~\mathrm{kg/m^3}$, $\Delta\rho = 200~\mathrm{kg/m^3}$. The computational domain length $L = 1~\mathrm{m}$ and the simulation time $t = 1~\mathrm{ms}$.

A key feature of this case is that the fluid state spans well across the pseudo-boiling line of $n$-dodecane. The fluid is in a supercritical liquid-like state at the wave peak, whereas it is in a vapor-like state at the trough. Although the flow field is smooth, thermodynamic derivatives such as the speed of sound exhibit strong nonlinear spatial variations. Under such conditions, standard conservative methods typically produce pressure oscillations.

\begin{figure}[h]
\centering
\includegraphics[width=0.85\textwidth]{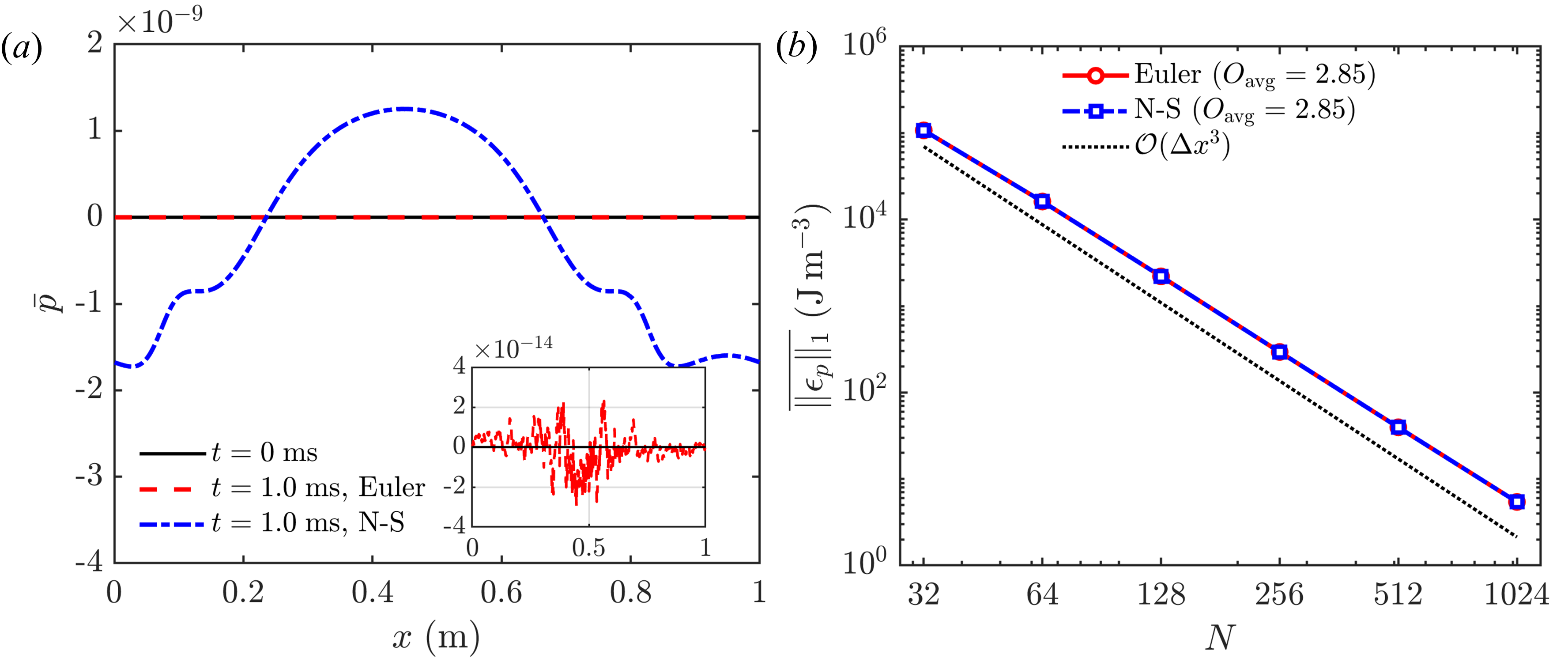}
\caption{(a) Pressure distribution at $t = 1~\mathrm{ms}$ and (b) the $L_1$ norm of the time-averaged energy conservation error. Results of the Smooth Isobaric Density Wave Calculation.}
\label{fig2}
\end{figure}

With a CFL number of 0.5, we evaluate the re-projection error on grids with $N = 32, 64, 128, 256, 512, 1024$; the results are shown in Fig.~\ref{fig2}. Fig.~\ref{fig2}(a) presents the results for $N = 1024$ at $t = 1~\mathrm{ms}$. For the Euler equations, the normalized pressure $\bar{p} = (p - p_0)/p_0$ is consistently maintained near machine precision, demonstrating that the RFHP method effectively suppresses pressure oscillations in multicomponent supercritical fluids. Meanwhile, the normalized pressure for the NS equations fluctuates slightly around its initial value (on the order of $10^{-9}$), due to the combined effects of viscosity, heat conduction, and species diffusion. This indicates that the RFHP method not only eliminates numerical pressure oscillations in the Euler equations, but also preserves the natural pressure variations induced by dissipation in the NS equations.

Fig.~\ref{fig2}(b) shows the convergence of the re-projection error with respect to the grid size. To eliminate the influence of error fluctuations at a single sampling instant, we take the time average of the re-projection error over the interval $[t_1, t_2] = [0.9, 1]~\mathrm{ms}$, with $L^1 = \overline{\|\epsilon_p\|_1}$ defined as:
\begin{equation}
\overline{\|\epsilon_p\|_1} = \frac{1}{(t_2 - t_1)L} \sum_{n=n_1}^{n_2} \sum_{i=1}^{N} \bigl|\epsilon_{p,i}^{n+1}\bigr|\,\Delta x\,\Delta t^n
\end{equation}
The results show that, under this configuration, the re-projection errors of the NS and Euler equations nearly coincide, and both exhibit a third-order convergence trend, consistent with the theoretical analysis. This confirms that the entropy term $\psi_s^n \Delta s$ in the re-projection error introduced by RFHP is dominated by numerical rather than physical entropy variations, further demonstrating that the evolution equations for the thermodynamic variables in the RFHP formulation of the NS equations are thermodynamically consistent.

\subsection{Isentropic Density Wave Test}

\begin{figure}[h]
\centering
\includegraphics[width=0.85\textwidth]{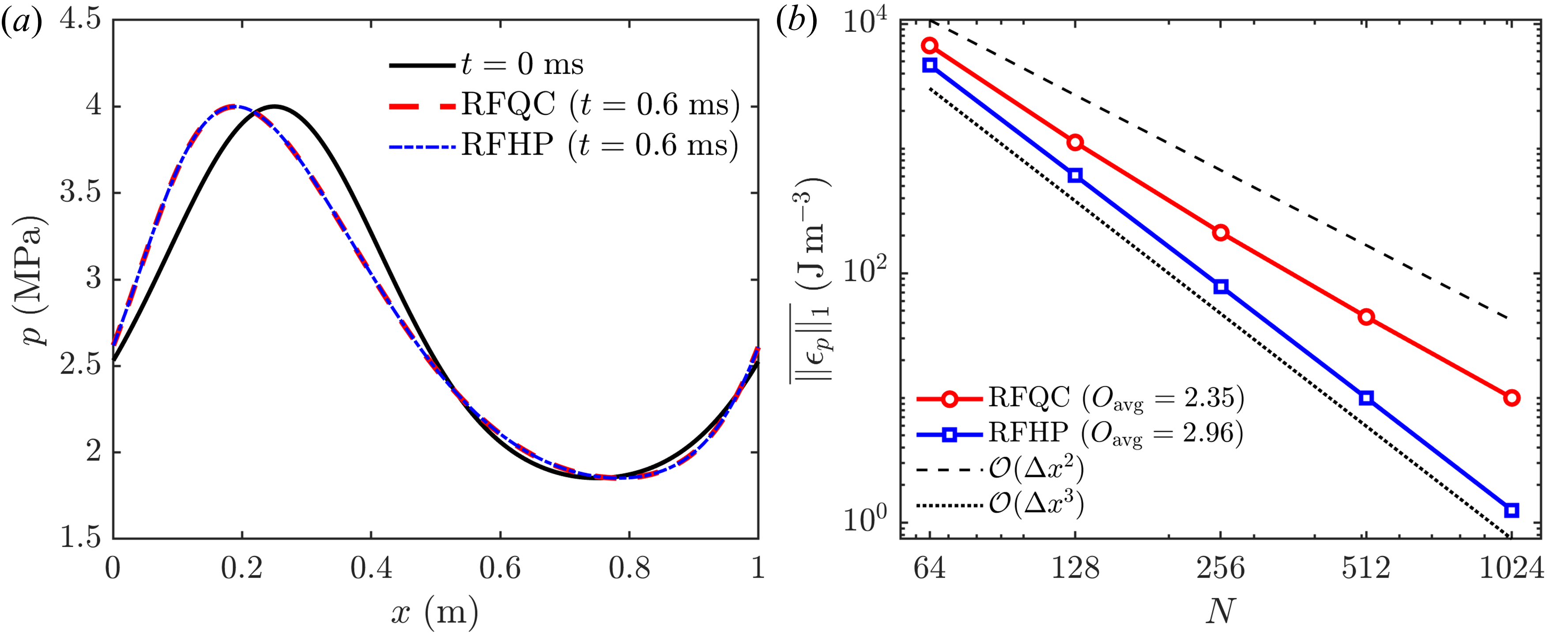}
\includegraphics[width=0.85\textwidth]{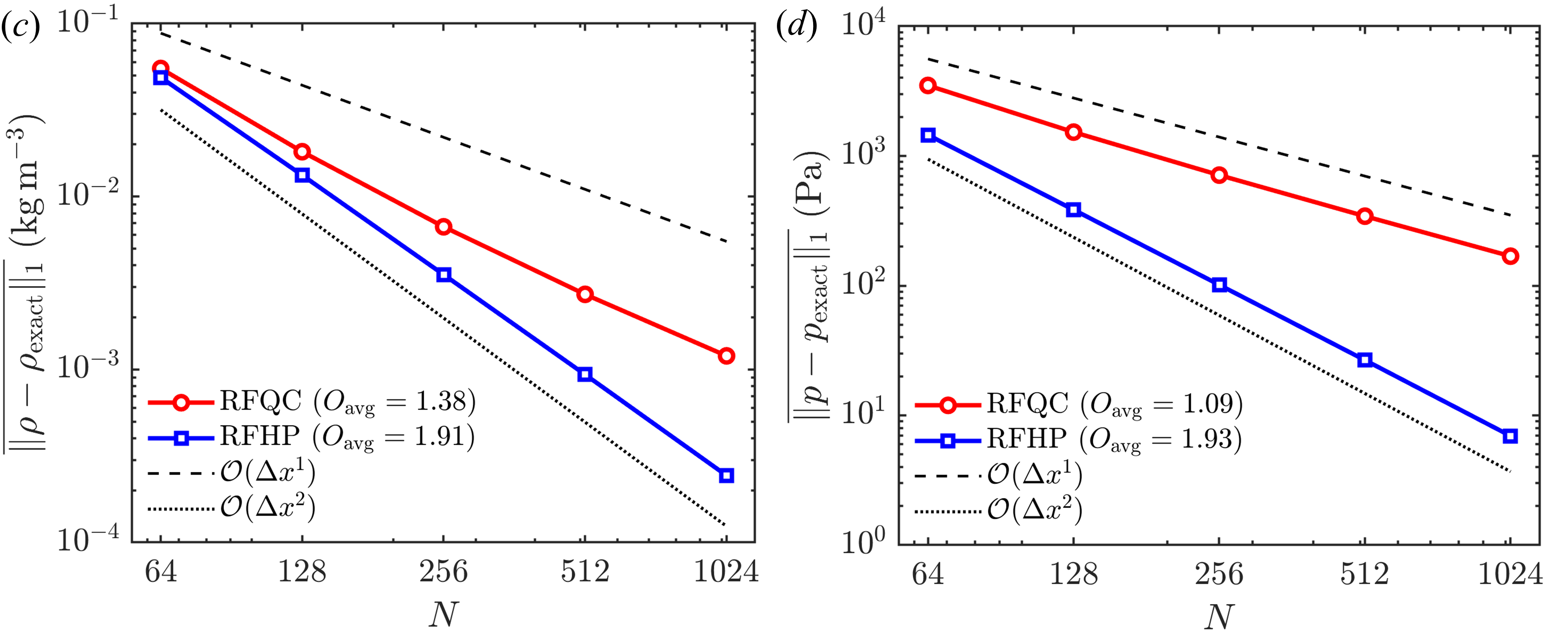}
\caption{(a) Pressure distribution at $t = 0.6~\mathrm{ms}$, (b) the $L_1$ norm of the energy conservation error, (c) the $L_1$ norm of the density error, (d) the $L_1$ norm of the pressure error. Results of the Smooth Isentropic Density Wave Calculation.}
\label{fig3}
\end{figure}

Under isobaric conditions, since $p_0 = p^* = \Pi_0 = \text{const}$, the RFHP method reduces to the RFQC method. To confirm that RFHP indeed eliminates the second-order isentropic curvature term $\psi_{pp}^n (\Delta p)^2$ in the re-projection error, we next test a smooth supercritical isentropic density wave with a pressure gradient.
The initial density follows the same sinusoidal profile as in the isobaric case, Eq.~\eqref{eq:rho_wave}, with $\rho_0 = 300~\mathrm{kg/m^3}$ and $\Delta\rho = 50~\mathrm{kg/m^3}$. The isentropic reference state is taken at the wave peak, where $p_0 = 4~\mathrm{MPa}$, and the velocity is $u_0 = 100~\mathrm{m/s}$. With domain length $L = 1~\mathrm{m}$, simulation time $t = 0.6~\mathrm{ms}$, and $\mathrm{CFL} = 0.5$, we run calculations on grids with $N = 32, 64, 128, 256, 512, 1024$ to evaluate the re-projection error. Meanwhile, we employ the method of characteristics to compute the exact solution of this isentropic wave and assess the global density and pressure errors. The results are shown in Fig.~\ref{fig3}.

Fig.~\ref{fig3}(a) shows the results for $N = 1024$ at $t = 0.6~\mathrm{ms}$. After $0.6~\mathrm{ms}$, the wave has propagated without developing discontinuities, and the two methods agree closely. However, significant differences emerge in their re-projection and global errors. Fig.~\ref{fig3}(b) displays the convergence of the time-averaged re-projection error over $[t_1, t_2] = [0.5, 0.6]~\mathrm{ms}$ with respect to the grid size. With a pressure gradient present, the re-projection error of RFHP exhibits a third-order convergence trend, whereas that of RFQC is only second-order, confirming that RFHP eliminates the second-order isentropic curvature term.

We further examine the error convergence of density and pressure relative to the exact solution over $[0.5, 0.6]~\mathrm{ms}$. Unlike the single-step re-projection error, these errors accumulate over time and are defined as:
\begin{equation}
\overline{\|q - q_{\mathrm{exact}}\|_1} = \frac{1}{(t_2 - t_1)L} \sum_{n=n_1}^{n_2} \sum_{i=1}^{N} \bigl|q_i^{n+1} - q_{\mathrm{exact},i}^{n+1}\bigr|\,\Delta x\,\Delta t^n,
\end{equation}
where $q$ denotes either density or pressure. Fig.~\ref{fig3}(c) and (d) show that both errors in RFHP exhibit a second-order convergence trend, matching the order of the space--time discretization. By contrast, since the energy conservation error of RFQC is locally second-order, its accumulation over multiple steps degrades the accuracy of the flow variables: under second-order space--time discretization, the convergence rates of RFQC drop to $O(\Delta x^{1.38})$ for density and $O(\Delta x^{1.09})$ for pressure. Overall, these results confirm that, while suppressing pressure oscillations, RFHP preserves the convergence behavior of first- and second-order Godunov methods and maintains thermodynamic consistency with the NS equations. Next, we solve a series of Riemann problems to further verify the accuracy and robustness of RFHP.

\subsection{Complete Evaporated Flash Evaporation Riemann Problem}
``Flash evaporation'' is a rapid phase transition driven by depressurization, commonly encountered in fuel injection processes of high-pressure internal combustion engines and scramjets. In the flash evaporation Riemann problem (FeRP), the fluid crossing the saturation line induces a discontinuity in the speed of sound, which in turn leads to rarefaction wave splitting and the formation of non-classical expansion shocks \cite{Bai2026FeRP}. Our previous work \cite{Bai2026RFQC1} demonstrated the accuracy of the RFQC method for FeRPs; here, we further show that RFHP also offers significant advantages for this class of problems. It is worth noting that in our previous verification, the pressure equation of the PB method was discretized with central differences, whereas here we adopt a finite volume discretization consistent with the HLLC solver, yielding more accurate PB results than in Ref.~\cite{Bai2026RFQC1}. For the following one-dimensional test cases, we provide MATLAB code for the four methods in~\ref{app:code}, which can reproduce the results below. For all the following test cases, the domain size is $x = 1~\mathrm{m}$, with grid size $N = 500$ and $\mathrm{CFL} = 0.5$.

\begin{figure}[h]
\centering
\includegraphics[width=0.85\textwidth]{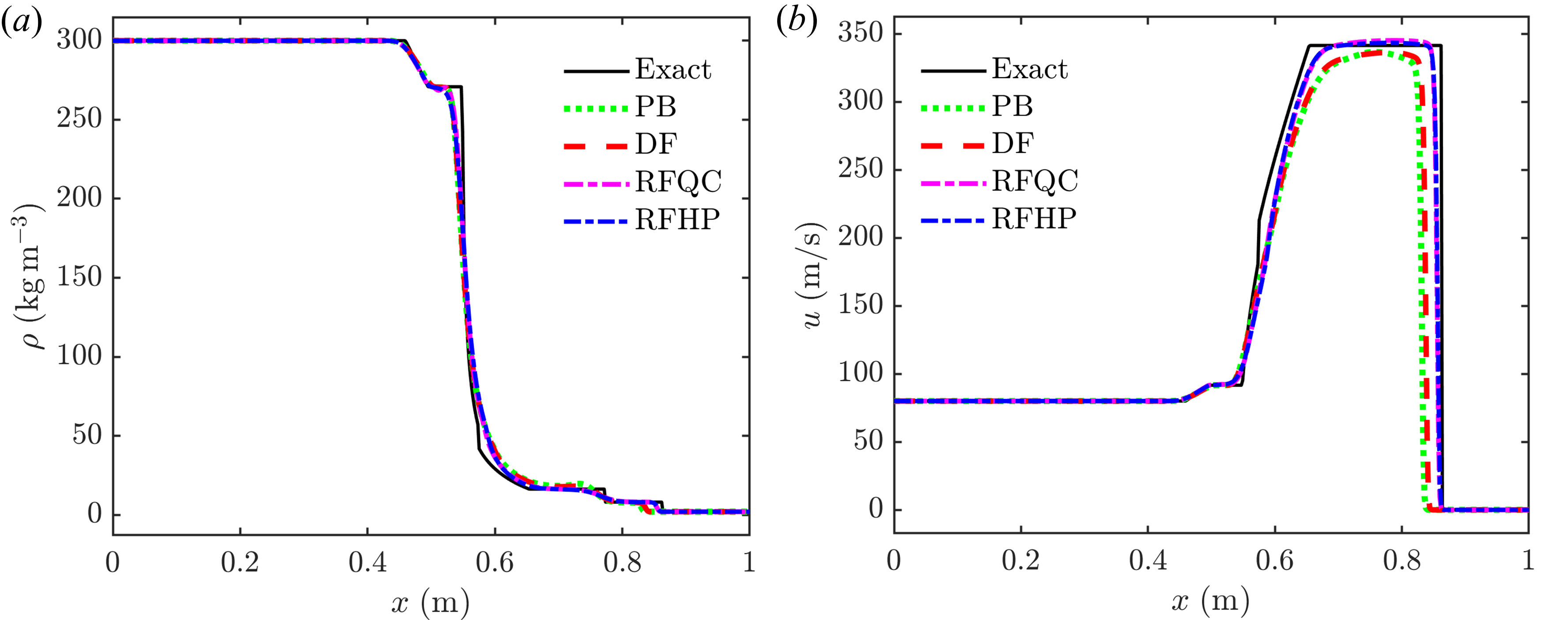}
\includegraphics[width=0.85\textwidth]{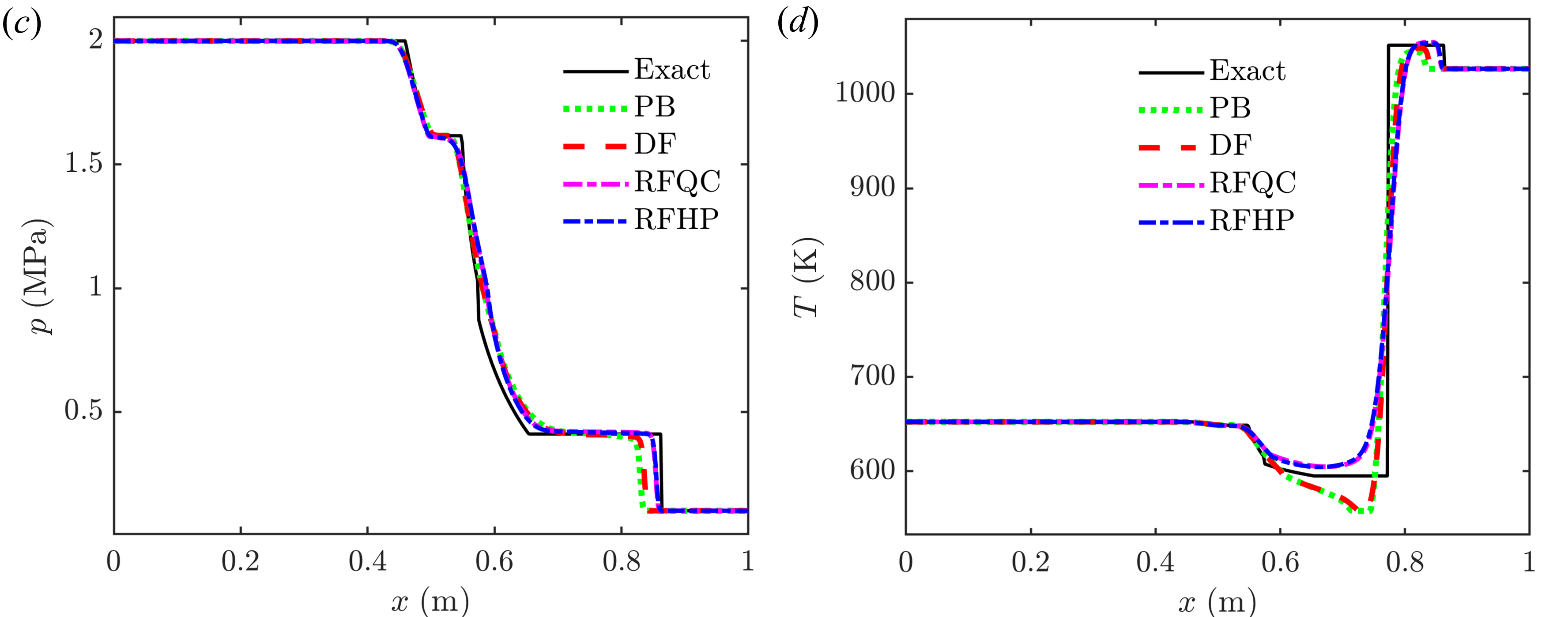}
\caption{(a) Density, (b) Velocity, (c) Pressure, (d) Temperature. Results of the Complete evaporated FeRP Calculation.}
\label{fig4}
\end{figure}

In scramjet engines, fuel absorbs heat in the cooling channels and is injected into the relatively low-pressure combustor, where flash evaporation often occurs due to expansion. When the initial temperature is relatively high, the fluid undergoes complete flash evaporation. In this scenario, the expansion branch traverses the two-phase region, crossing both the liquid and vapor saturation lines, generating split rarefaction waves and non-classical expansion shocks. The initial conditions corresponding to this physical process are listed in Table~\ref{tab:CE_FeRP}.
\begin{table}[H]
    \centering
    \caption{Initial Values for the Completely Evaporated FeRP Calculation}
    \label{tab:CE_FeRP}
    \begin{tabular}{ccccc}
        \toprule
       State & $p$ (Pa) & $\rho$ ($\mathrm{kg \,m^{-3}}$) & $T$ (K) & $u$ ($\mathrm{m \, s^{-1}}$) \\
        \midrule
        Left&  $2 \times 10^6$ & 300 & 652.4& 80  \\
        Right&  $1 \times 10^5$ & 2 & 1026.8 & 0  \\
        \bottomrule
    \end{tabular}
\end{table}
The computational domain length is $x = 1~\mathrm{m}$, with a simulation time of $t = 0.8~\mathrm{ms}$, a grid size of $N = 500$, and a CFL number of 0.5. Fig.~\ref{fig4} compares the four methods against the exact solution. The rarefaction wave splitting and expansion shock within the expansion branch are clearly visible in the exact solutions shown in Figs.~\ref{fig4}(a) and (b). All four methods agree reasonably well with the exact solution. Among them, RFHP and RFQC outperform the other two in predicting the temperature in the two-phase region (approximately $x = 0.56$--$0.78$), the intermediate velocity, and the shock position.

\subsection{Incomplete Evaporated Flash Evaporation Riemann Problem}
\begin{figure}[h]
\centering
\includegraphics[width=0.85\textwidth]{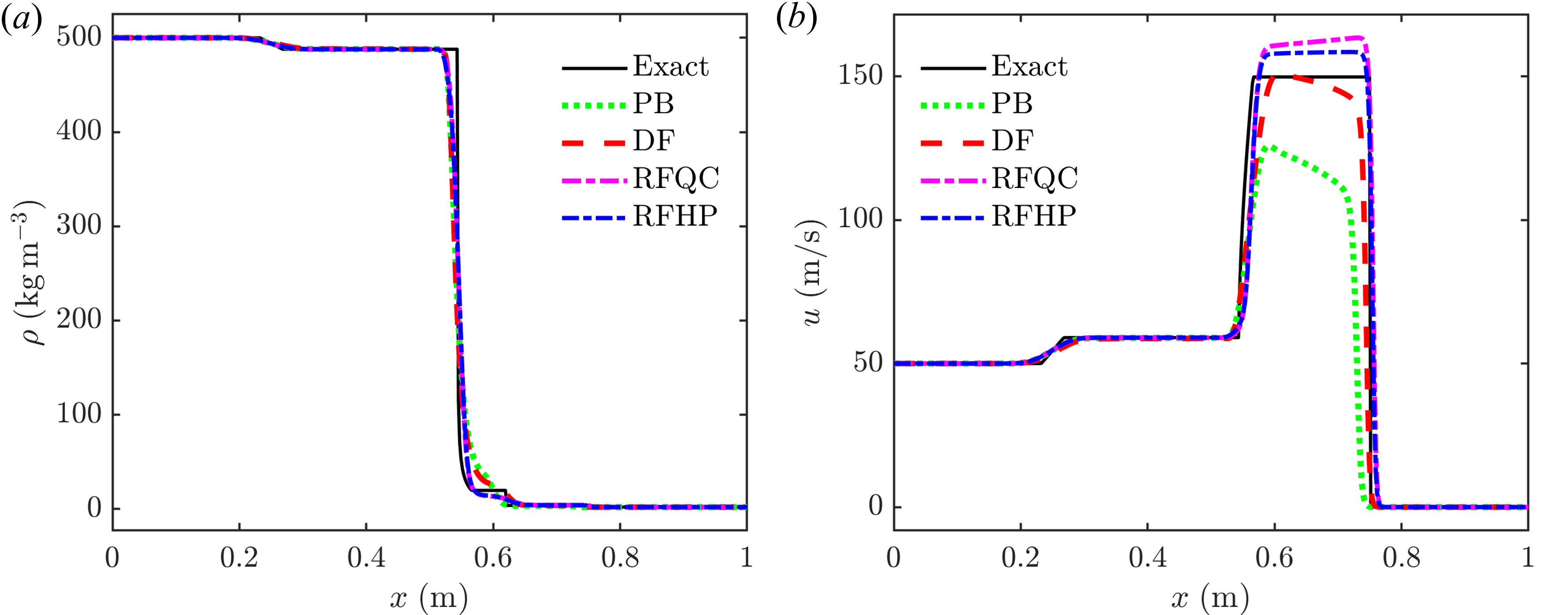}
\includegraphics[width=0.85\textwidth]{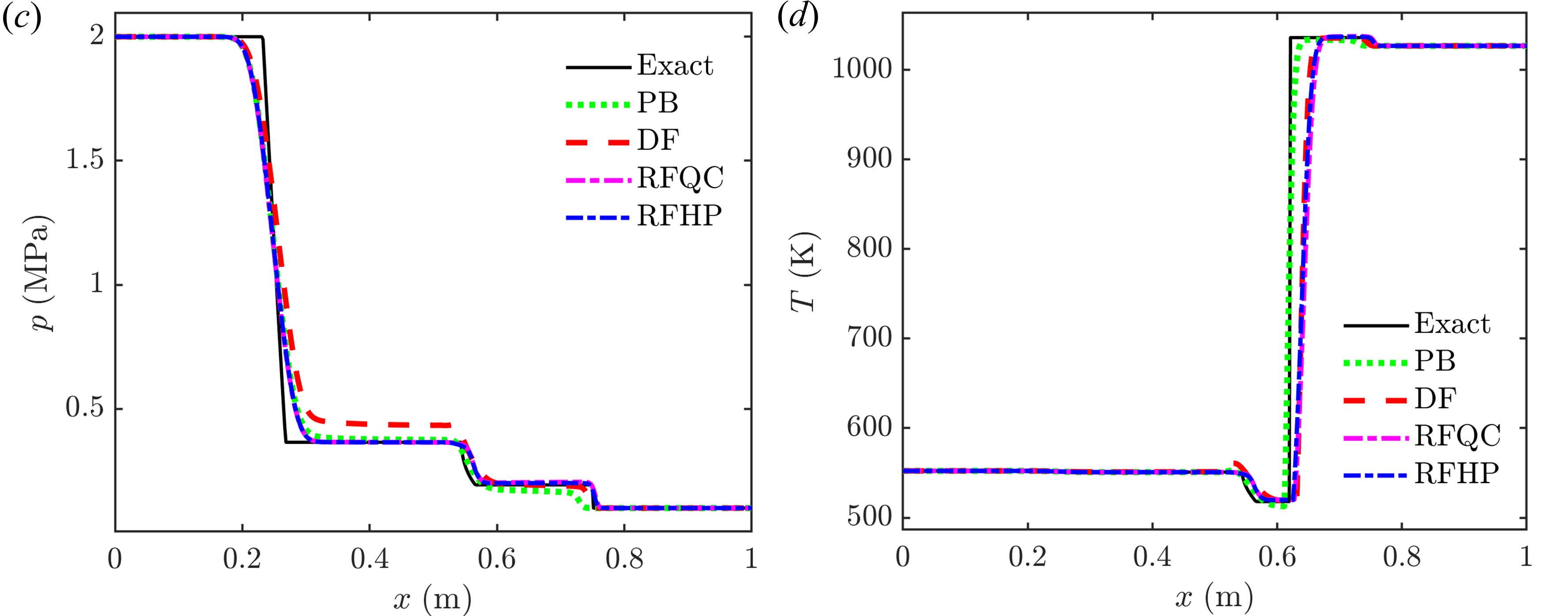}
\caption{(a) Density, (b) Velocity, (c) Pressure, (d) Temperature. Results of the Incompletely Evaporated FeRP Calculation.}
\label{fig5}
\end{figure}

In scramjet engines operating at low Mach numbers, the fuel absorbs less heat and undergoes incomplete flash evaporation. Consequently, the expansion branch of the Riemann solution crosses the saturation line only once, generating split rarefaction waves. Nevertheless, the speed of sound undergoes a significant discontinuity, causing sharp variations in thermodynamic properties. The initial conditions for this incomplete FeRP are listed in Table~\ref{tab:IE_FeRP}, with simulation time $t = 0.8~\mathrm{ms}$. The results are shown in Fig.~\ref{fig5}.
\begin{table}[H]
    \centering
    \caption{Initial Values for the Incompletely Evaporated FeRP Calculation}
    \label{tab:IE_FeRP}
    \begin{tabular}{ccccc}
        \toprule
       State & $p$ (Pa) & $\rho$ ($\mathrm{kg \,m^{-3}}$) & $T$ (K) & $u$ ($\mathrm{m \, s^{-1}}$) \\
        \midrule
        Left&  $2 \times 10^6$ & 500 & 552.3& 50  \\
        Right&  $1 \times 10^5$ & 2 & 1026.8 & 0  \\
        \bottomrule
    \end{tabular}
\end{table}

In this case, RFHP demonstrates the best agreement with the exact solution; its predicted pressure, temperature, and shock position all match closely. By contrast, the DF method noticeably overestimates the intermediate pressure, whereas the PB method clearly underestimates the intermediate velocity. Moreover, both the DF and PB methods generate a non-physical temperature rise near the head of the rarefaction wave.

\subsection{Subcritical Impinging Riemann Problem}
Subcritical liquid impingement frequently occurs in impinging injectors and fuel pipelines. Subcritical liquids exhibit extremely high stiffness; consequently, their collision generates intense shock waves. Based on this physical background, we select the initial conditions listed in Table~\ref{tab:SIRP}, with simulation time $t = 0.5~\mathrm{ms}$. For the DF method, we set $\mathrm{CFL} = 0.2$ due to numerical stability issues.

\begin{table}[H]
    \centering
    \caption{Initial Values for the Subcritical Impinging RP Calculation}
    \label{tab:SIRP}
    \begin{tabular}{ccccc}
        \toprule
       State & $p$ (Pa) & $\rho$ ($\mathrm{kg \,m^{-3}}$) & $T$ (K) & $u$ ($\mathrm{m \, s^{-1}}$) \\
        \midrule
        Left&  $1 \times 10^6$ & 550 & 497.3 & 50  \\
        Right&  $1 \times 10^6$ & 550 & 497.3 & 0  \\
        \bottomrule
    \end{tabular}
\end{table}

\begin{figure}[H]
\centering
\includegraphics[width=0.85\textwidth]{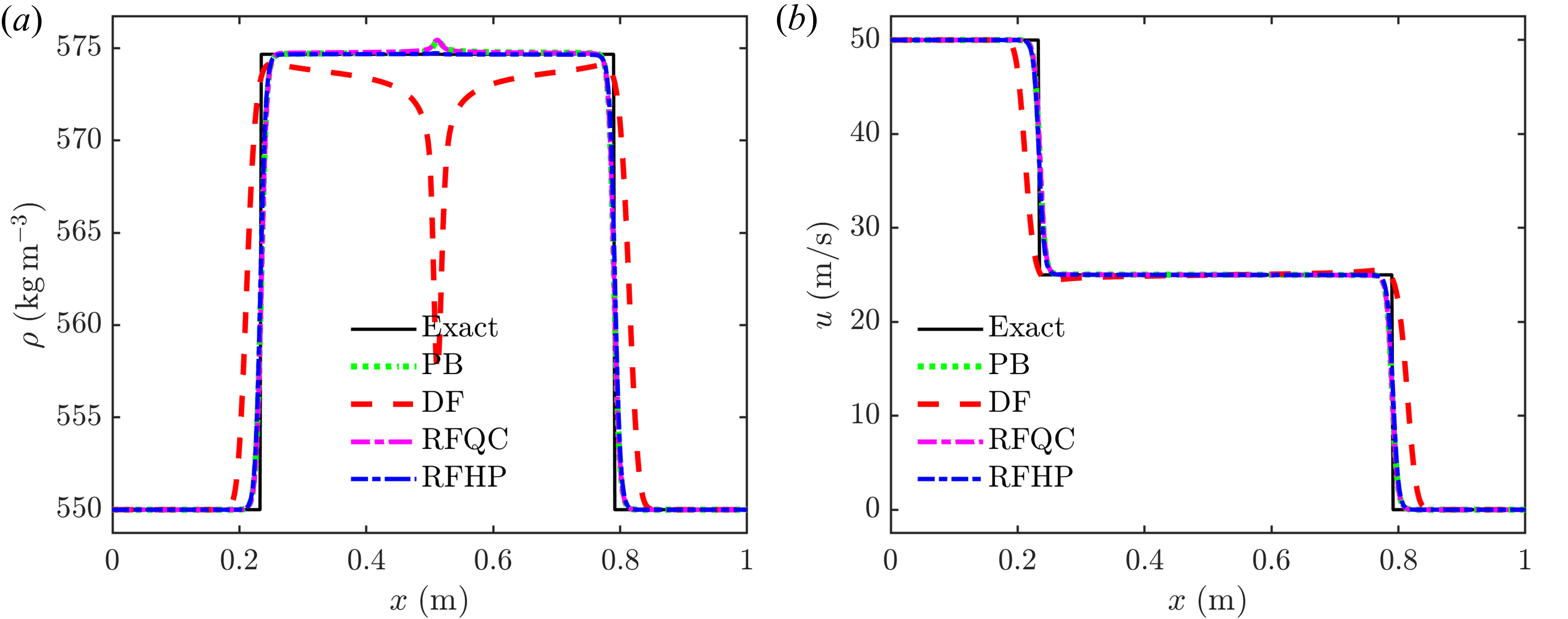}
\includegraphics[width=0.85\textwidth]{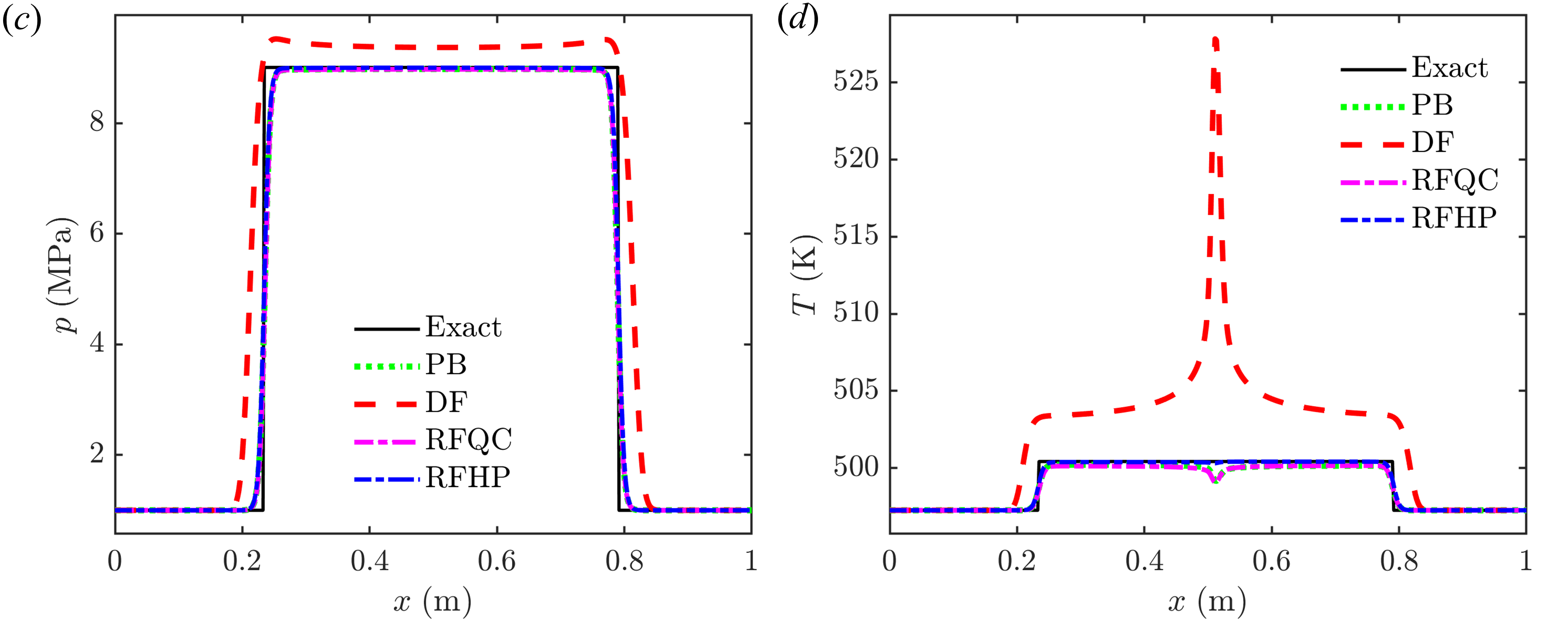}
\caption{(a) Density, (b) Velocity, (c) Pressure, (d) Temperature. Results of the Subcritical Impinging RP Calculation.}
\label{fig6}
\end{figure}

Fig.~\ref{fig6} compares the four methods against the exact solution for the subcritical impinging Riemann problem. In this case, the RFHP results show excellent agreement with the exact solution, clearly outperforming the other three methods. However, both the DF and PB methods exhibit varying degrees of local non-physical artifacts near the initial discontinuity, manifesting primarily as abnormal density dips or spikes. This type of error corresponds to the classic overheating problem~\cite{Menikoff1994}. Compared with the results in Ref.~\cite{Bai2026RFQC1}, the RFQC method also suffers from overheating because of the larger CFL number in this test.

\subsection{Liquid-Upwind Anomaly Problem}
The Liquid-Upwind Anomaly (LUA) arises in the RFQC method for a class of extreme phase-change problems with high-speed advection. Specifically, when computing Riemann problems that simultaneously involve phase change and high-speed advection with the liquid phase on the upwind side, the RFQC method produces an anomalous rarefaction wave, and the resulting error does not converge with grid refinement or increased reconstruction order. The root cause of LUA lies in the interaction between the prediction error of the first-order tangent approximation for non-smooth thermodynamic states and the large jump across the initial discontinuity, which prevents the pressure in the two-phase region from rising properly \cite{Bai2026RFQC2}. However, since RFHP adopts a secant line rather than a tangent line to approximate the internal energy--pressure curve on the isentropic plane, it largely avoids LUA. The initial conditions are listed in Table~\ref{tab:LUA}, with simulation time $t = 0.6~\mathrm{ms}$.

\begin{figure}[ht]
\centering
\includegraphics[width=0.85\textwidth]{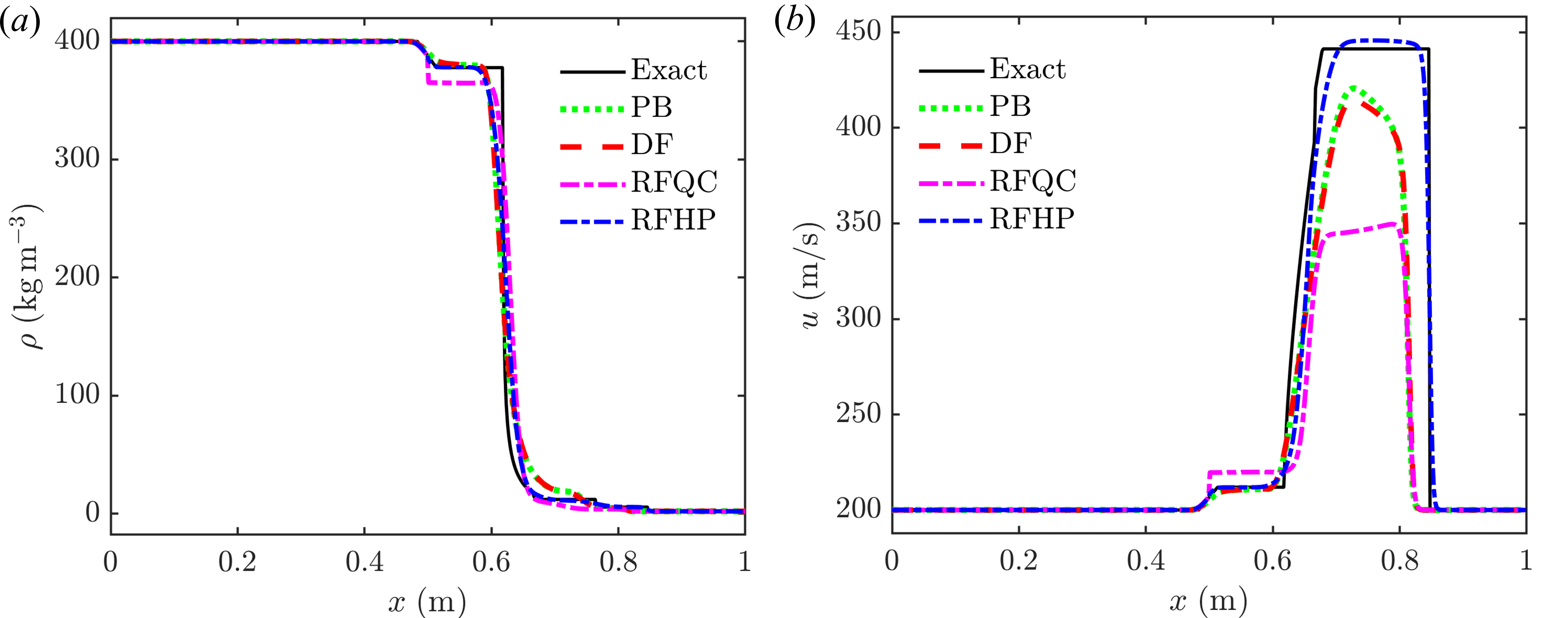}
\includegraphics[width=0.85\textwidth]{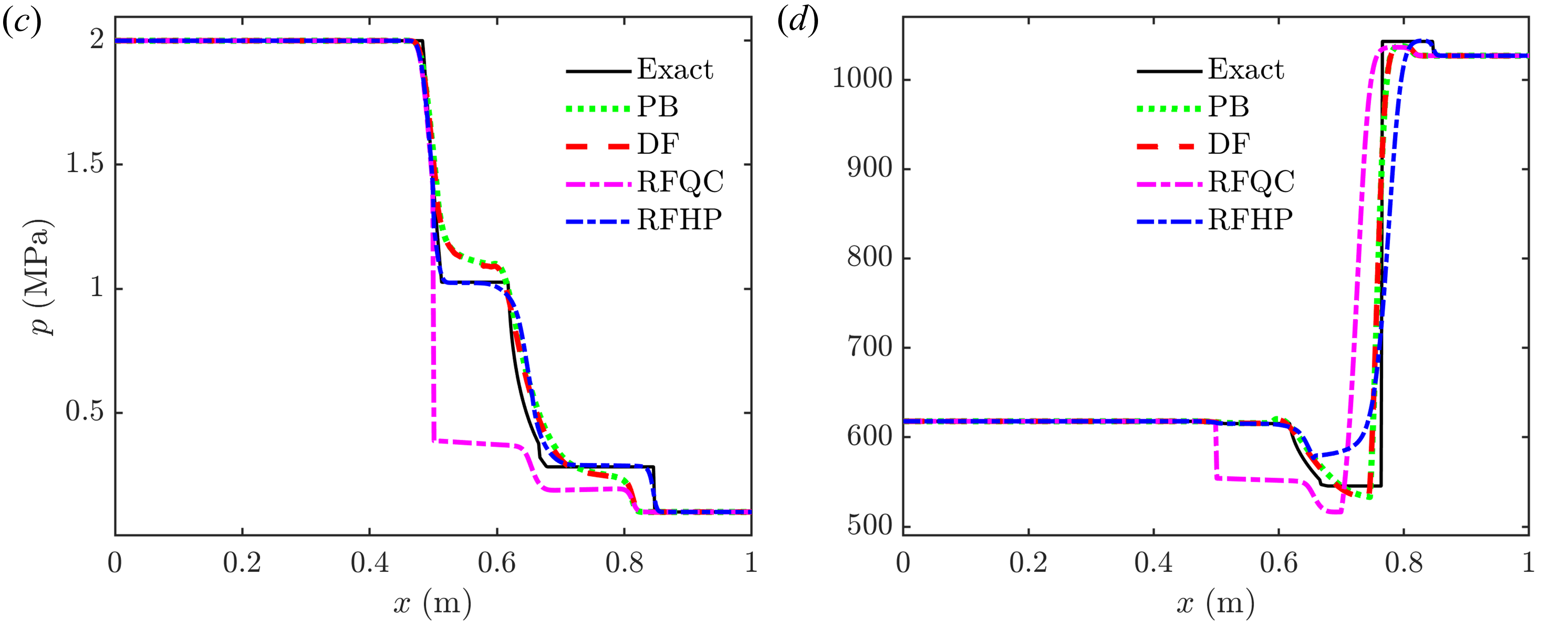}
\caption{(a) Density, (b) Velocity, (c) Pressure, (d) Temperature. Results of the Liquid-Upwind Anomaly RP Calculation.}
\label{fig7}
\end{figure}

Fig.~\ref{fig7} compares the four methods against the exact solution for the LUA Riemann problem. In this case, $n$-dodecane undergoes isentropic expansion and phase change, resulting in rarefaction wave splitting and an expansion shock. The RFHP results agree well with the exact solution, markedly outperforming the other three methods. Owing to LUA, the RFQC method leaves a large, non-evolving jump at the initial discontinuity, causing significant errors in the downstream flow field. Meanwhile, due to the extremely high advection velocity, the non-conservative errors of the PB and DF methods are amplified and become substantial as well, manifesting primarily as an overestimated pressure at the phase-change point, underestimated intermediate pressure and velocity, and a shifted shock position.

\begin{table}[H]
    \centering
    \caption{Initial Values for the Liquid-Upwind Anomaly RP Calculation}
    \label{tab:LUA}
    \begin{tabular}{ccccc}
        \toprule
       State & $p$ (Pa) & $\rho$ ($\mathrm{kg \,m^{-3}}$) & $T$ (K) & $u$ ($\mathrm{m \, s^{-1}}$) \\
        \midrule
        Left&  $2 \times 10^6$ & 400 & 617.9& 200  \\
        Right&  $1 \times 10^5$ & 2 & 1026.8 & 200  \\
        \bottomrule
    \end{tabular}
\end{table}

Overall, the verification above demonstrates that RFHP offers significant advantages in oscillation-free performance, thermodynamic consistency, conservation accuracy, and shock capturing for complex phase-change Riemann problems.

\section{Two-Dimensional Multicomponent NS Equation Simulations}

Now, we employ the RFHP method with second-order space--time discretization to simulate a liquid $n$-dodecane--nitrogen temporal mixing layer, a nitrogen shock--$n$-dodecane droplet interaction, and a phase-change $n$-dodecane jet in a supersonic nitrogen crossflow. Together, these three cases cover mixing at large vapor--liquid density ratios, phase change, and shock waves, posing challenges for existing methods.

\subsection{Temporal Mixing Layer Problem}

During fuel injection, the velocity shear between the fuel and ambient gas induces Kelvin--Helmholtz instability, which in turn promotes interface entrainment, vortex evolution, and species mixing. Under transcritical conditions, the mixing process is also accompanied by thermodynamic property variations and vapor--liquid phase change, imposing stricter requirements on the stability and thermodynamic consistency of numerical methods. We adopt the transcritical temporal mixing layer (TML) problem \cite{Miller2001} to further verify the RFHP method. The thermodynamic conditions follow the transcritical $n$-dodecane--nitrogen mixing layer of Zhang et al.~\cite{Zhang2024}, and the initial velocity perturbation follows the formulation of Masi et al.~\cite{Masi2013}. All initial perturbation parameters are identical to those in Ref.~\cite{Zhang2024}.

\begin{figure}[!ht]
\centering
\includegraphics[width=0.95\textwidth]{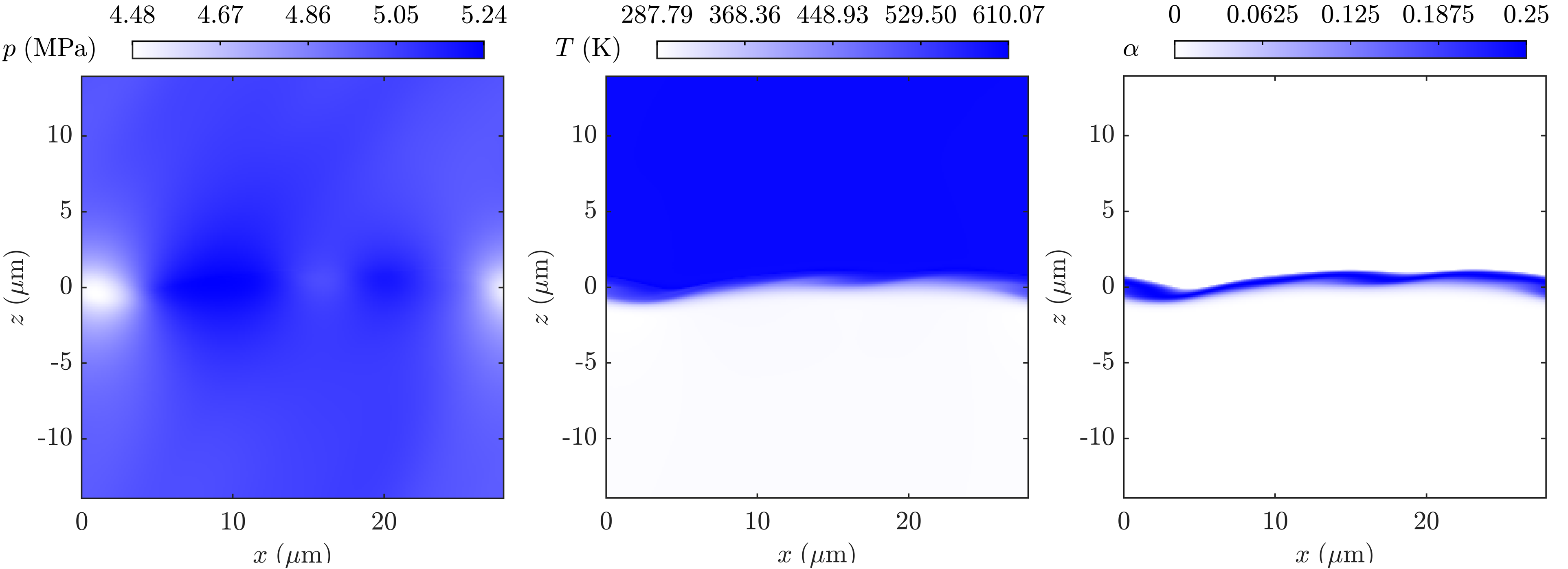}
\includegraphics[width=0.95\textwidth]{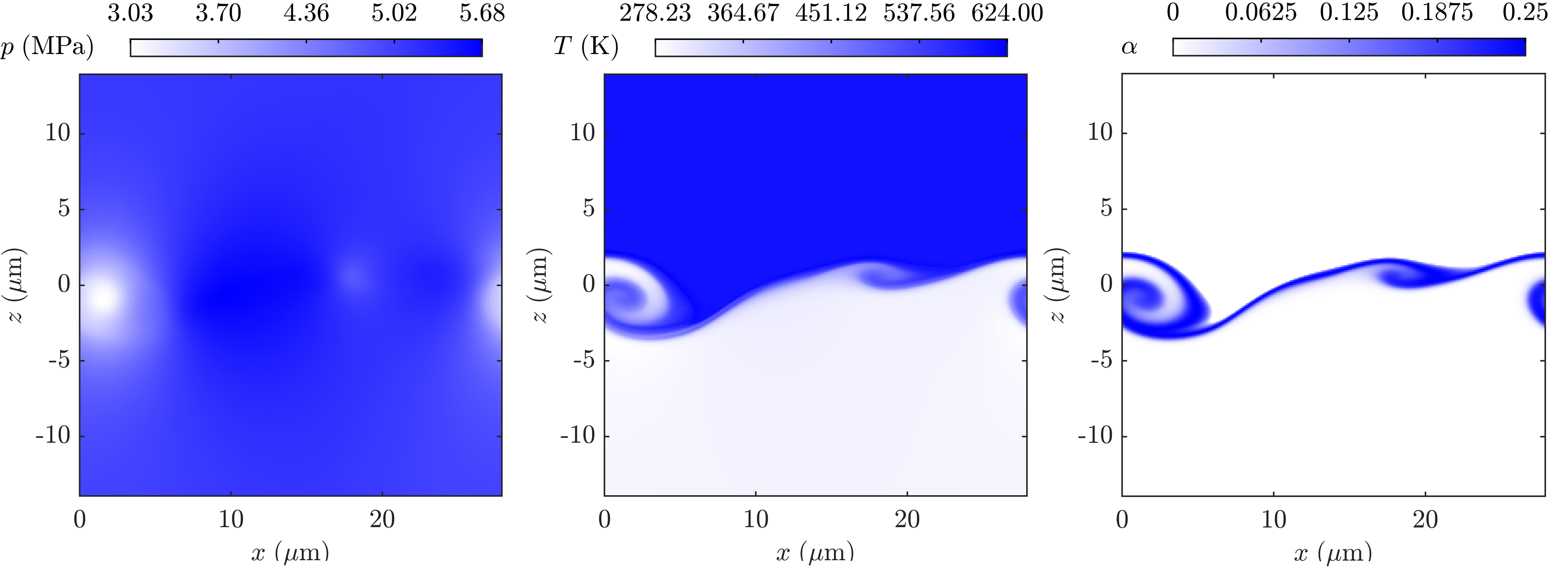}
\caption{Results of the Temporal Mixing Layer Simulation (top: $t = 0.1~\mathrm{\mu s}$; bottom: $t = 0.2~\mathrm{\mu s}$).}
\label{fig8}
\end{figure}

The upper half of the computational domain contains $n$-dodecane and the lower half nitrogen; the two fluids flow in opposite directions along the $x$-axis, both at an initial pressure of $5 \times 10^6~\mathrm{Pa}$. The initial temperature, density, and velocity of $n$-dodecane are $600~\mathrm{K}$, $469.83~\mathrm{kg/m}^3$, and $77.94~\mathrm{m/s}$, respectively, while those of nitrogen are $293~\mathrm{K}$, $58.46~\mathrm{kg/m}^3$, and $-134.27~\mathrm{m/s}$. We apply periodic boundary conditions in the streamwise direction and non-reflecting outflow boundary conditions in the transverse direction. The computational domain is a square with $x = z = 2.79 \times 10^{-5}~\mathrm{m}$, discretized on a $256 \times 256$ Cartesian grid. The results are shown in Fig.~\ref{fig8}.

Fig.~\ref{fig8} displays the pressure, temperature, and two-phase interface indicator $\alpha = (1-\beta)\beta$ of the mixing layer at $t = 0.1~\mathrm{\mu s}$ and $t = 0.2~\mathrm{\mu s}$. When $\alpha = 0$, the fluid is in a single-phase state; when $\alpha > 0$, it is in a vapor--liquid two-phase coexistence state. Over time, the mixing layer loses stability and undergoes mixing and entrainment, with its evolution agreeing well with the results of Zhang et al.~\cite{Zhang2024}. Inside such a large-density-ratio mixing layer, heat transfer and diffusion drive $n$-dodecane through transcritical transition and phase change, which typically induces pressure oscillations in conservative schemes. In Fig.~\ref{fig8}, the RFHP pressure distribution remains very smooth within the mixing layer, demonstrating oscillation-free performance.

\subsection{Shock--Droplet Interaction Problem}

\begin{figure}[htbp]
\centering
\includegraphics[width=0.46\textwidth]{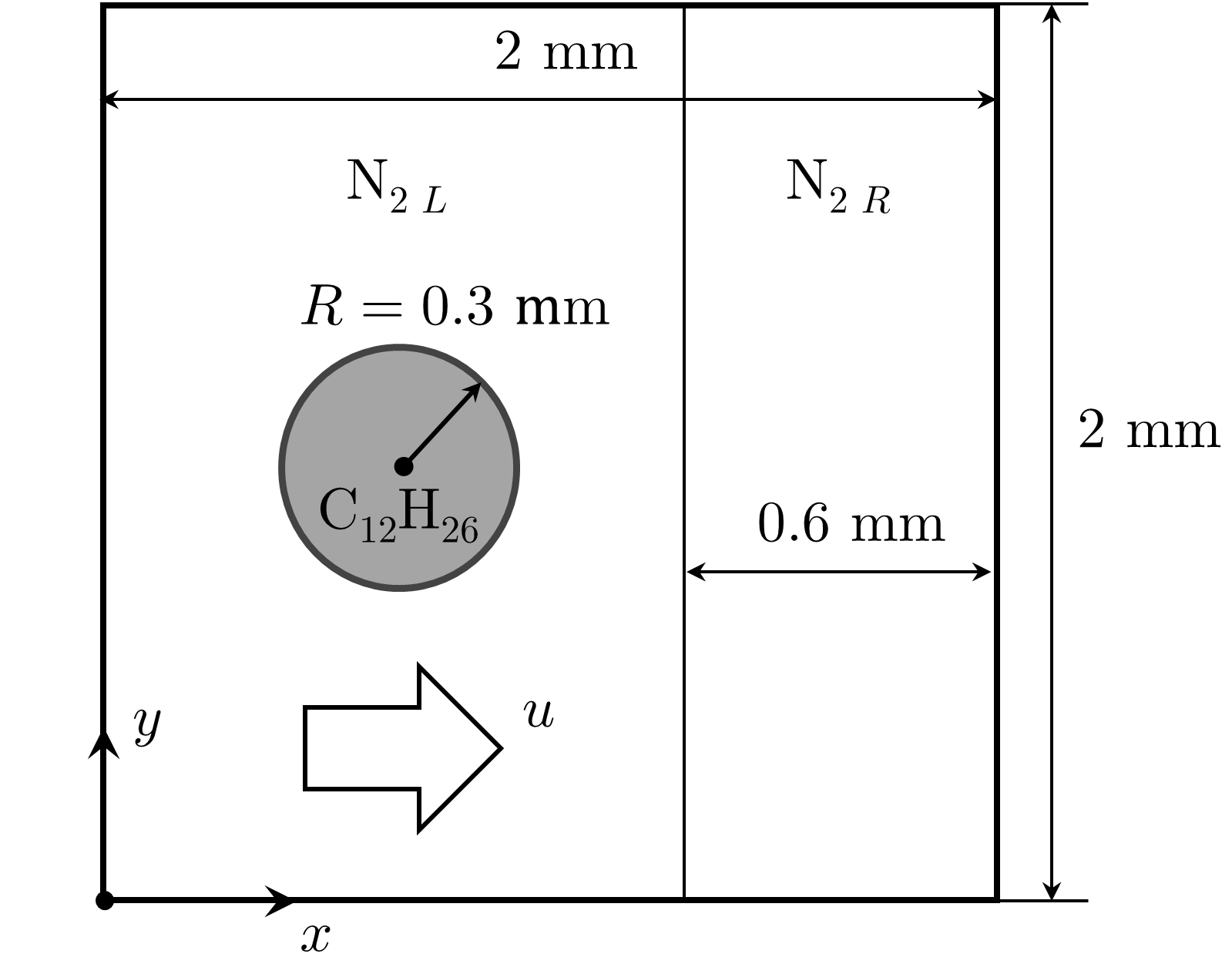}
\caption{Computational Conditions for the Shock Wave--Droplet Interaction}
\label{fig9}
\end{figure}

In rocket engines, the interaction of fuel droplets with shock waves generated by injection and combustion induces interface deformation and breakup. We design a test case of a nitrogen shock wave striking an $n$-dodecane droplet to verify the numerical stability of the RFHP method in such two-dimensional multicomponent flows. The computational domain is a square of side length $L = 2~\mathrm{mm}$, with the schematic and boundary conditions shown in Fig.~\ref{fig9}. Initially, a liquid $n$-dodecane droplet of radius $R = 0.3~\mathrm{mm}$ centered at $(0.8, 1.0)~\mathrm{mm}$ is surrounded by pure nitrogen. The droplet and surrounding nitrogen are in mechanical and thermal equilibrium, both at pressure $p_{\mathrm{C_{12}}} = p_{\mathrm{N_2 L}} = 3~\mathrm{MPa}$ and temperature $T_{\mathrm{C_{12}}} = T_{\mathrm{N_2 L}} = 500~\mathrm{K}$, corresponding to densities $\rho_{\mathrm{C_{12}}} = 555.748~\mathrm{kg/m}^3$ and $\rho_{\mathrm{N_2 L}} = 20.027~\mathrm{kg/m}^3$, respectively. We introduce a pressure and density discontinuity at $x = 1.4~\mathrm{mm}$ to generate a shock wave; for $x > 1.4~\mathrm{mm}$, the nitrogen pressure and density are $p_{\mathrm{N_2 R}} = 12~\mathrm{MPa}$ and $\rho_{\mathrm{N_2 R}} = 40~\mathrm{kg/m}^3$, respectively. The initial velocity is uniform throughout the domain at $u = 100~\mathrm{m/s}$. To demonstrate the robustness of the computation, we do not apply smoothing across the initial droplet interface.

\begin{figure}[!ht]
\centering
\includegraphics[width=0.98\textwidth]{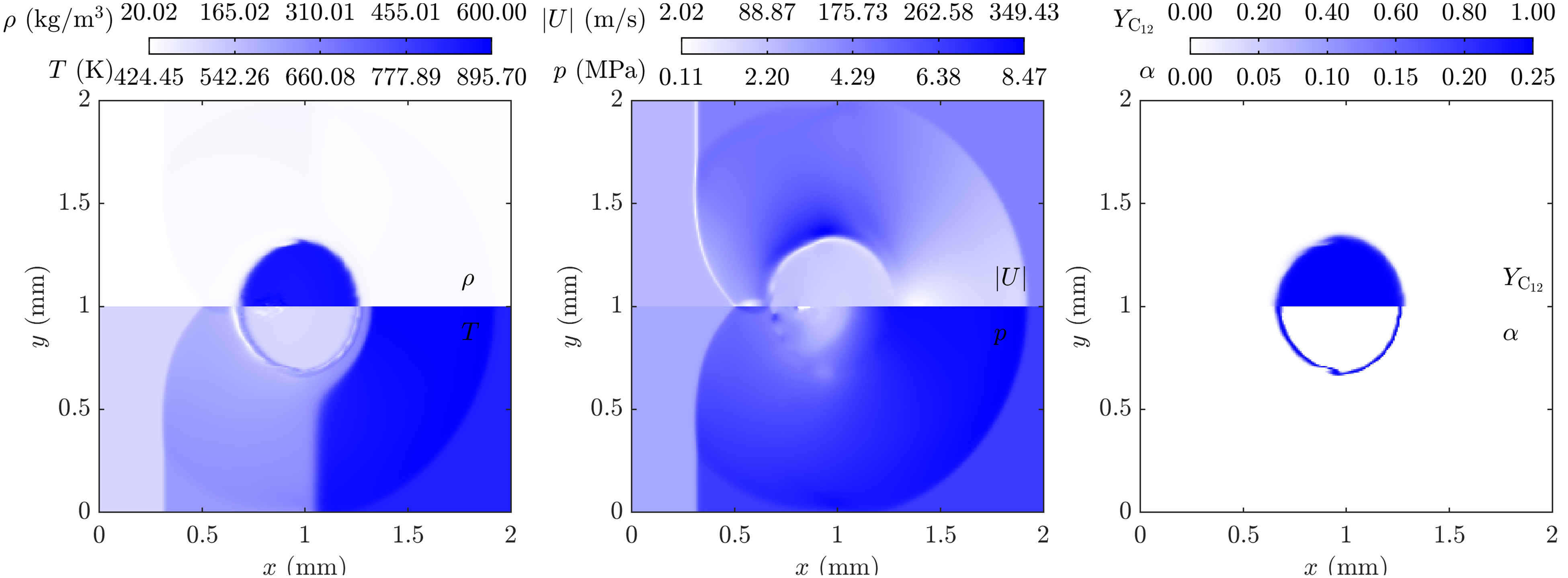}
\includegraphics[width=0.98\textwidth]{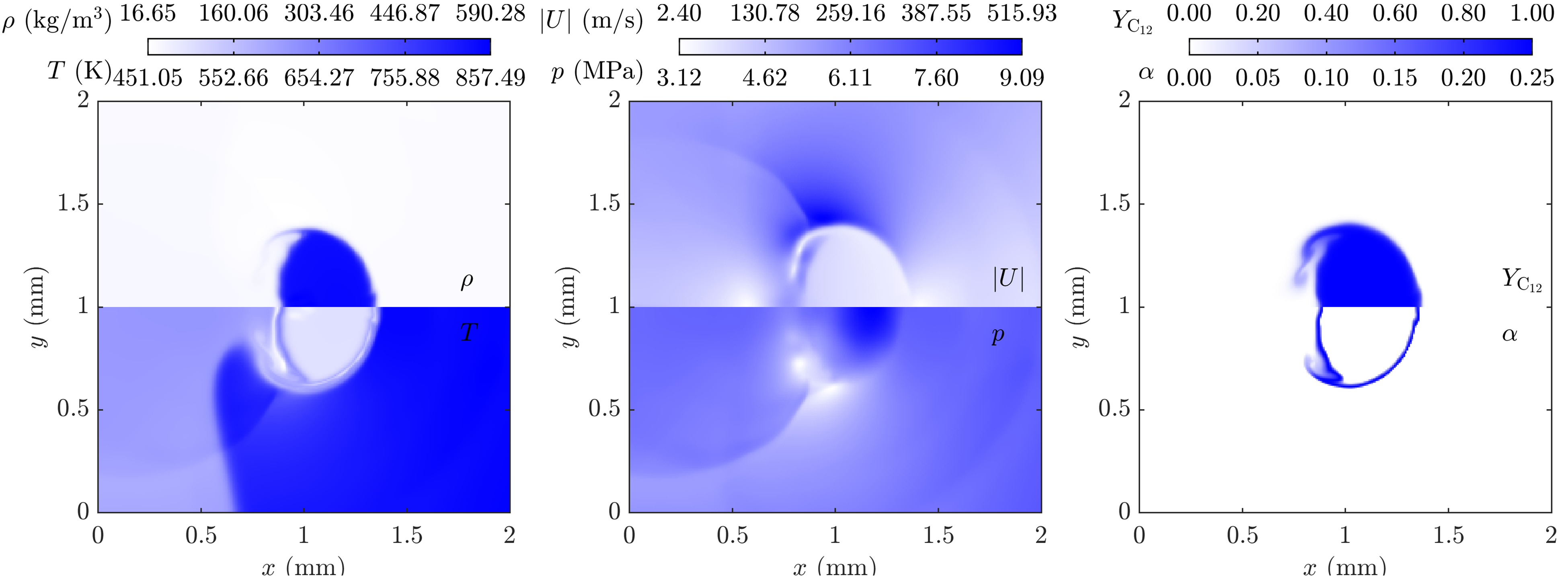}
\caption{Results of the Shock--Droplet Interaction Simulation (top: $t = 2~\mathrm{\mu s}$; bottom: $t = 4~\mathrm{\mu s}$).}
\label{fig10}
\end{figure}

We discretize the domain on a $256 \times 256$ uniform grid and set $\mathrm{CFL} = 0.2$. Fig.~\ref{fig10} shows the density, temperature, pressure, velocity, $n$-dodecane mass fraction, and vapor--liquid two-phase distributions at $t = 2~\mathrm{\mu s}$ and $t = 4~\mathrm{\mu s}$ to examine pressure-wave reflection and transmission, droplet deformation, and interfacial phase change during the shock--droplet interaction.

At $t = 2~\mathrm{\mu s}$, the droplet has passed through the shock wave generated by the initial discontinuity and is crossing the contact discontinuity. At this instant, pressure waves reflect inside the droplet, forming an extremely low-pressure region. By $t = 4~\mathrm{\mu s}$, the droplet has completely crossed the contact discontinuity behind the initial shock wave, and the internal pressure field gradually becomes smooth. Subjected to impact and shear from the surrounding high-speed nitrogen, the droplet undergoes strong deformation and interfacial entrainment. Across the large-density-ratio interface, the pressure distribution remains smooth and free of oscillations. Meanwhile, temperature variations appear at the two-phase mixing interface due to the VLE constraint under isobaric conditions.

\subsection{Phase-Change Jet in a Supersonic Crossflow}

In scramjet engines, liquid fuel is typically injected transversely into a high-temperature supersonic crossflow, and the jet--crossflow interaction induces complex shock structures. After absorbing sufficient heat in the cooling channels, the fuel also undergoes flash evaporation upon entering the lower-pressure combustor, imposing stringent stability requirements on real fluid numerical methods. We design a test case of an $n$-dodecane phase-change jet in a supersonic nitrogen crossflow to verify the applicability of RFHP to such complex flows.

\begin{figure}[htbp]
\centering
\includegraphics[width=0.55\textwidth]{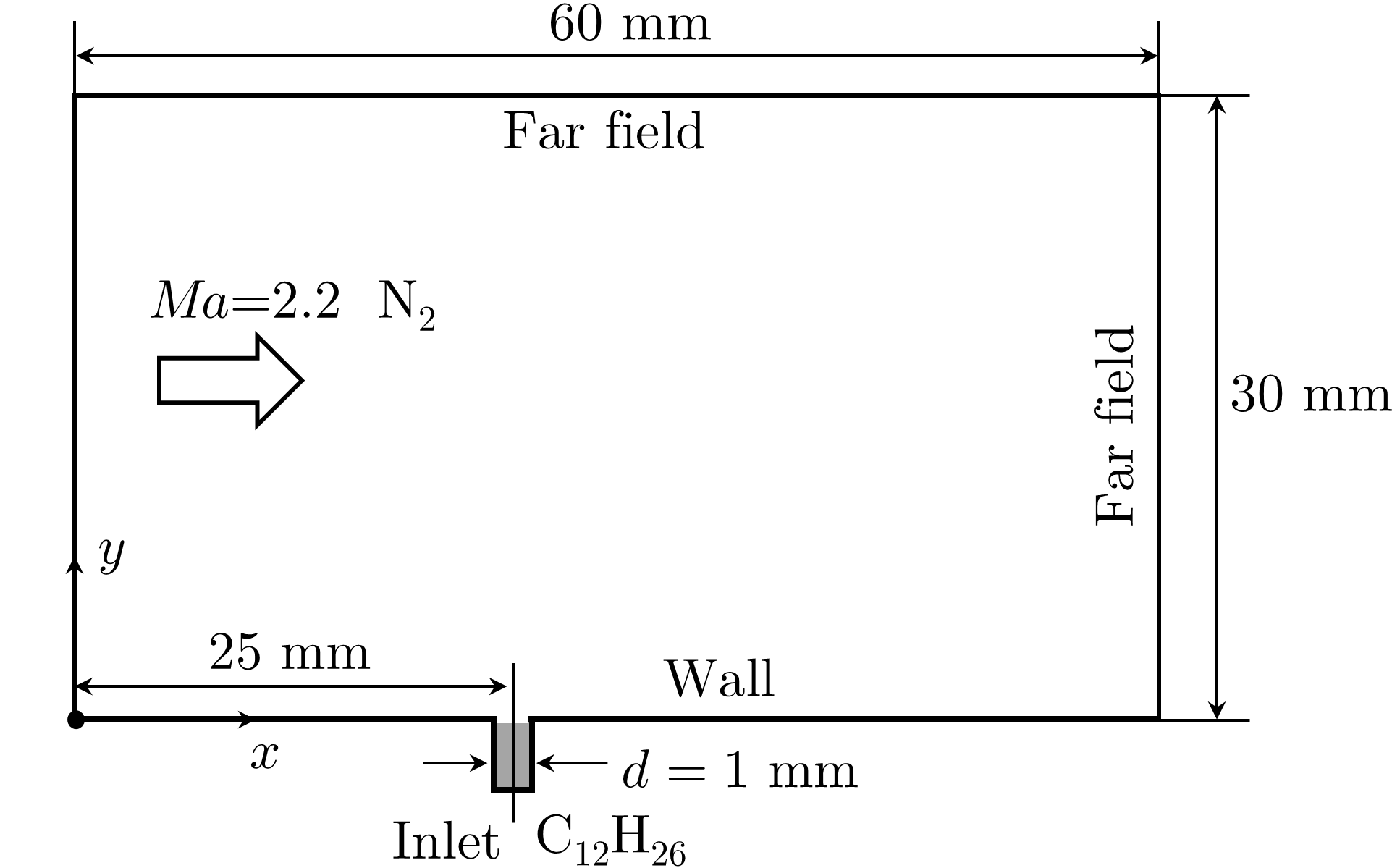}
\caption{Computational configuration and boundary conditions for a phase-changing jet in a supersonic crossflow.}
\label{fig11}
\end{figure}

Fig.~\ref{fig11} illustrates the computational domain and boundary conditions. The domain has length $L = 60~\mathrm{mm}$ and height $H = 30~\mathrm{mm}$, with a fuel injector ($d = 1~\mathrm{mm}$ wide, $2~\mathrm{mm}$ long) on the bottom wall whose exit center lies $25~\mathrm{mm}$ from the left boundary. The supersonic inflow conditions follow the Mach 5 scramjet simulation of Li et al.~\cite{Li2014}, with $p_{\mathrm{N_2}} = 33235~\mathrm{Pa}$, $\rho_{\mathrm{N_2}} = 0.2~\mathrm{kg/m}^3$, and $T_{\mathrm{N_2}} = 560~\mathrm{K}$. The vapor region is initialized at $u_{\mathrm{N_2}} = 1045~\mathrm{m/s}$ ($Ma = 2.2$), with a turbulent boundary layer ($\delta = 2~\mathrm{mm}$) featuring a $1/7$-power-law velocity profile along the bottom wall.

Inside the injector, pure $n$-dodecane is initialized at $p_{\mathrm{C_{12}}} = 3 \times 10^6~\mathrm{Pa}$ and $\rho_{\mathrm{C_{12}}} = 400~\mathrm{kg/m}^3$, corresponding to fuel sufficiently heated to $629.4~\mathrm{K}$. A total-pressure boundary condition is imposed at the injector inlet so that the jet develops naturally under the pressure difference. We apply non-reflecting conditions to the left, right, and top boundaries of the main domain, and no-slip adiabatic conditions to all remaining solid walls.

We use a non-uniform grid refined near the injector exit ($\Delta_x = \Delta_y = 5 \times 10^{-5}~\mathrm{m}$), expanding in the main domain at a stretching ratio of $1.005$ toward the far field. The grid totals approximately $1.58 \times 10^5$ cells, with computational $\mathrm{CFL} = 0.8$.

\begin{figure}[htbp]
\centering
\includegraphics[width=0.98\textwidth]{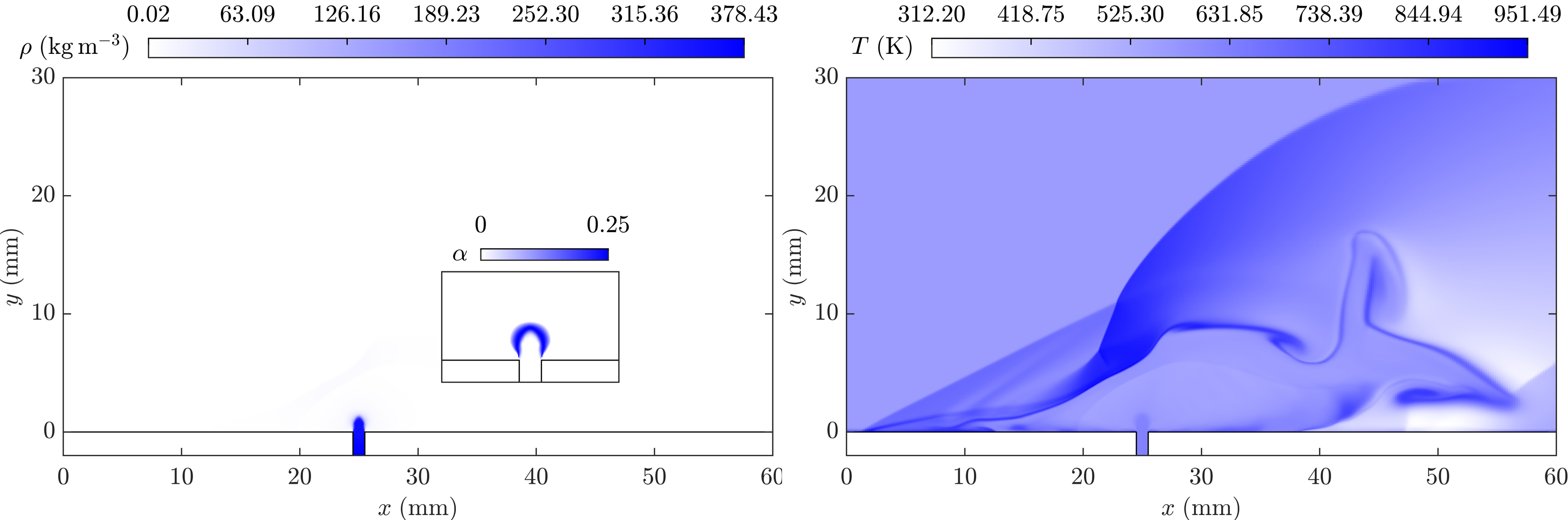}
\includegraphics[width=0.98\textwidth]{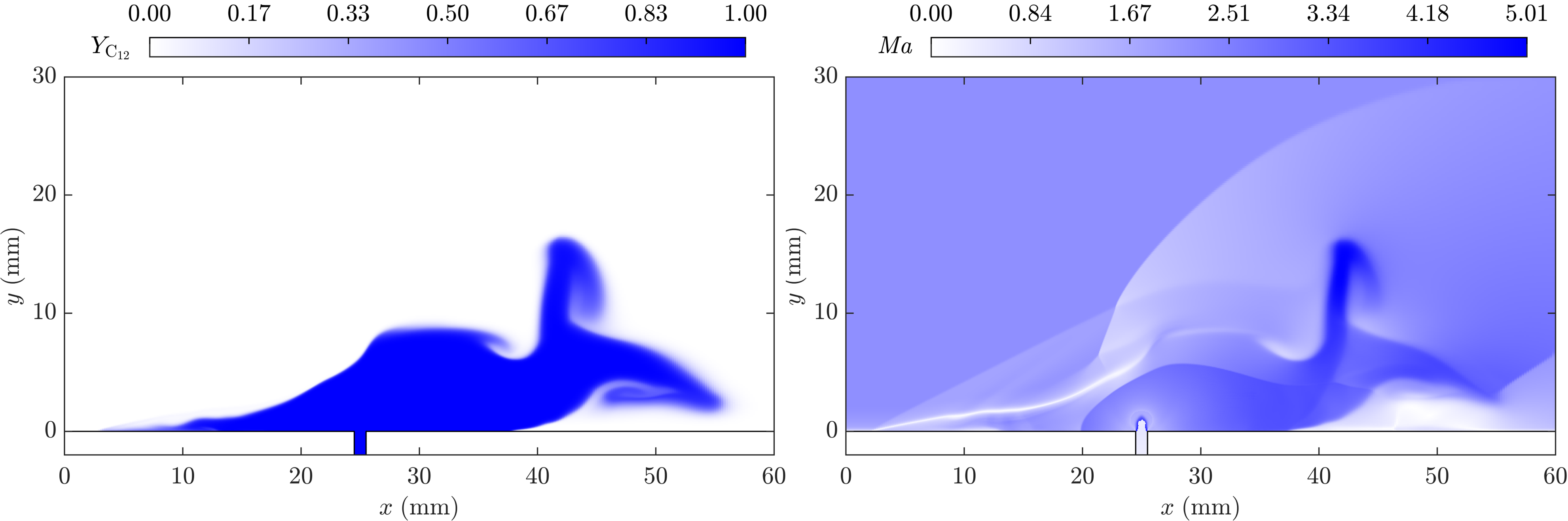}
\caption{Results of the phase-changing jet simulation in a supersonic crossflow at $t=48~\mathrm{\mu s}$.}
\label{fig12}
\end{figure}

Fig.~\ref{fig12} presents the density, temperature, $n$-dodecane mass fraction, and Mach number contours at $t = 48~\mathrm{\mu s}$. The density contour includes a magnified inset of the two-phase interface indicator $\alpha = \beta(1 - \beta)$ to examine vapor--liquid phase change in the jet. Injected from high to low pressure, the dense $n$-dodecane flashes from liquid to vapor within a very small region, forming an oval-shaped evaporation front. The $\alpha$ contour further confirms this liquid--vapor expansion phase change. Meanwhile, the Mach number contour shows a jump from subsonic to supersonic near the evaporation front, caused by the sharp drop in sound speed during phase change. The temperature and Mach number contours clearly reveal complex wave structures from the jet--crossflow interaction: a separation shock forms near the entrance due to boundary-layer separation, followed by a strong bow shock induced by the transverse jet, behind which the temperature reaches approximately $950~\mathrm{K}$. These wave structures further drive shear and mixing, dispersing $n$-dodecane vapor widely into the downstream nitrogen stream.

Overall, these results demonstrate that RFHP achieves oscillation-free property, robustness, and reliable shock capturing across large-density-ratio vapor--liquid mixing, shock--interface interactions, and supersonic jet mixing, highlighting its potential for large-scale engineering applications.

\section{Conclusion}

To address spurious pressure oscillations in conservative Godunov-type finite volume schemes for real fluids, we propose the RFHP method and its consistent formulation for the multicomponent NS equations. The main conclusions are as follows:

In Godunov methods, the projection step is physically equivalent to the instantaneous isochoric--adiabatic mixing of real-fluid parcels in different states into thermodynamic equilibrium; the resulting pressure changes give rise to spurious pressure oscillations.
 Based on this physical insight, RFHP extracts thermodynamic information from the isentropic internal energy--pressure relation and evolves it synchronously with the Euler equations, thereby eliminating pressure oscillations.

In the NS equations, heat and mass transfer naturally induce pressure variations in an initially isobaric flow. By incorporating source terms into the thermodynamic-parameter advection equations, RFHP recovers these physical pressure variations while eliminating spurious oscillations. Numerical tests confirm that the local energy conservation errors introduced by RFHP scale as $O(\Delta t^3)$ for both the NS and Euler equations, demonstrating the thermodynamic consistency of its numerical evolution.

Phase-change Riemann problem tests show that RFHP outperforms the other oscillation-free schemes considered, achieving a favorable balance among conservation, oscillation-free performance, and shock-capturing capability. Two-dimensional simulations further confirm its strong robustness and accuracy in complex flows involving phase change, shock waves, and large-density-ratio vapor--liquid interfaces.

Oscillation-free methods for real fluids often introduce energy errors that limit overall accuracy to first order under high-order discretization. To address this, RFHP employs trapezoidal integration for pressure recovery followed by thermodynamic re-projection. Without requiring high-order thermodynamic derivatives, it achieves error convergence consistent with high-resolution Godunov methods, offering a viable route toward higher accuracy for this class of schemes. In fact, achieving even higher-order accuracy is also constrained by conversions between conservative and non-conservative variables \cite{Coralic2014}. This process introduces additional interpolations of conservative variables and further induces thermodynamic inconsistency, making numerical stability difficult to maintain for real fluids governed by nonlinear EoS. Our future work will therefore focus not only on improving the conservation accuracy of oscillation-free real-fluid methods, but also on maintaining their numerical stability in complex phase-change and shock-capturing problems.

\appendix
\section{Multicomponent Thermodynamic Relations}
\label{app:thermo}
Consider an $N$-component real fluid mixture under the HEM and VLE assumptions, where the mole fractions and mass fractions of the components are denoted by $\boldsymbol{z} = (z_1, \dots, z_N)^T$ and $\boldsymbol{Y} = (Y_1, \dots, Y_N)^T$, respectively, satisfying $\sum_{k=1}^{N} z_k = \sum_{k=1}^{N} Y_k = 1$. The conversion relations between mass fractions and mole fractions are:
\begin{equation}
    z_k = \frac{Y_k / M_k}{\sum_{j=1}^{N} Y_j / M_j}, \qquad M = \sum_{k=1}^{N} z_k M_k = \left(\sum_{k=1}^{N} \frac{Y_k}{M_k}\right)^{-1}
    \label{eq:app_z_y}
\end{equation}
where $M_k$ is the molar mass of component $k$, and $M$ is the average molar mass of the mixture.\par

Under local vapor--liquid thermodynamic equilibrium, the two phases satisfy mechanical, thermal, and chemical equilibrium \cite{Yi2019}:
\begin{equation}
    p_l = p_v = p, \qquad T_l = T_v = T, \qquad f_{k,l} = f_{k,v}, \quad k = 1, \dots, N
    \label{eq:app_vle}
\end{equation}
where subscripts $l$ and $v$ denote the liquid and vapor phases, respectively, and $f_k$ is the fugacity of component $k$. Introducing the vapor mole fraction $\beta \in [0, 1]$ unifies the description of single-phase ($\beta = 0$ or $\beta = 1$) and two-phase coexistence ($0 < \beta < 1$) states. Denoting the mole fractions of component $k$ in the liquid and vapor phases by $x_k$ and $y_k$, respectively, they satisfy:
\begin{equation}
    \sum_{k=1}^{N} x_k = \sum_{k=1}^{N} y_k = 1, \qquad z_k = \beta y_k + (1 - \beta) x_k.
    \label{eq:app_xy_rel}
\end{equation}
Defining the equilibrium constant $K_k = y_k / x_k$, the vapor mole fraction $\beta$ is determined by the Rachford--Rice equation:
\begin{equation}
    \sum_{k=1}^{N} \frac{z_k (1 - K_k)}{1 + (K_k - 1)\beta} = 0.
    \label{eq:app_rr}
\end{equation}\par

Within the HEM and VLE framework, the mixture density $\rho$, specific internal energy $e$ are given by the vapor--liquid two-phase mixing rules:
\begin{equation}
    \frac{M}{\rho} = \beta \frac{M_v}{\rho_v} + (1 - \beta)\frac{M_l}{\rho_l},
    \label{eq:app_mix_rho}
\end{equation}
\begin{equation}
    M e = \beta M_v e_v + (1 - \beta) M_l e_l,
    \label{eq:app_mix_e}
\end{equation}
where $M_v = \sum_{k=1}^{N} y_k M_k$ and $M_l = \sum_{k=1}^{N} x_k M_k$ are the average molar masses of the vapor and liquid phases, respectively, and $\rho_{v/l}, e_{v/l}$ are determined by the single-phase EoS.\par

From the isentropic compressibility $\kappa_s = \kappa_T - T\alpha_p^2 / (\rho C_p)$, isothermal compressibility $\kappa_T = (\partial \rho / \partial p)_{T,\boldsymbol{z}} / \rho$, and isobaric thermal expansion coefficient $\alpha_p = -(\partial \rho / \partial T)_{p,\boldsymbol{z}} / \rho$, the unified equilibrium speed of sound expression is obtained \cite{Tudisco2020}:
\begin{equation}
    c = \left[ \pderiv{\rho}{p}{T,\boldsymbol{z}} - \frac{T}{\rho^2}\pderiv{\rho}{T}{p,\boldsymbol{z}}^2 \left( \pderiv{e}{T}{p,\boldsymbol{z}} - \frac{p}{\rho^2}\pderiv{\rho}{T}{p,\boldsymbol{z}} \right)^{-1} \right]^{-1/2}.
    \label{eq:app_c}
\end{equation}
Each thermodynamic partial derivative in the equation can be obtained uniformly in both single-phase and two-phase regions via the analytical framework of Ref. \cite{Tudisco2020}.

\section{Multicomponent P-R Equation of State and Thermodynamic Quantities}
\label{app:PR_EOS}
The thermodynamic calculations in this paper employ the multicomponent P-R EoS \cite{Peng1976,Ma2017}, written as:
\begin{equation}
    p = \frac{RT}{V - b} - \frac{a}{V(V + b) + b(V - b)},
    \label{eq:app_pr}
\end{equation}
where $R = 8.31446\,\mathrm{J/(mol \cdot K)}$ is the universal gas constant, $V = M/\rho$ is the molar volume, $a$ is the energy parameter, and $b$ is the covolume parameter. For multicomponent mixtures, the van der Waals one-fluid mixing rules are adopted:
\begin{equation}
    a(T, \boldsymbol{\chi}) = \sum_{i=1}^{N}\sum_{j=1}^{N} \chi_i \chi_j a_{ij}(T), \qquad b(\boldsymbol{\chi}) = \sum_{i=1}^{N} \chi_i b_i.
    \label{eq:app_pr_mix}
\end{equation}
where $\boldsymbol{\chi} = (\chi_1, \dots, \chi_N)^T$ denotes the component mole fractions in the corresponding phase ($z_i$ for single phase, $x_i$ for liquid phase, and $y_i$ for vapor phase). Following the Harstad mixing rules \cite{Ma2017}, the cross-energy parameter $a_{ij}$ is defined as:
\begin{equation}
    a_{ij}(T) = a_{c,ij} \left[ 1 + c_{ij}\left( 1 - \sqrt{T / T_{c,ij}} \right) \right]^2.
    \label{eq:app_pr_aij}
\end{equation}
The parameters are defined as follows:
\begin{align}
    a_{c,ij} &= 0.457236\frac{R^2 T_{c,ij}^2}{p_{c,ij}}, \\
    b_i &= 0.077796 \frac{R T_{c,i}}{p_{c,i}}, \\
    c_{ij} &= 0.37464 + 1.54226\omega_{ij} - 0.26992\omega_{ij}^2.
\end{align}
The cross parameters are given by
\begin{equation}
\begin{aligned}
    Z_{c,ij} &= \frac{Z_{c,i}+Z_{c,j}}{2}, \qquad
    \omega_{ij} = \frac{\omega_i+\omega_j}{2}, \\
    T_{c,ij} &= \sqrt{T_{c,i}T_{c,j}}
    \left(\frac{2\sqrt{T_{c,i}T_{c,j}}}{T_{c,i}+T_{c,j}}\right)^{Z_{c,ij}}, \\
    V_{c,ij} &= \frac{1}{8}\left(V_{c,i}^{1/3}+V_{c,j}^{1/3}\right)^3, \qquad
    p_{c,ij} = \frac{Z_{c,ij}RT_{c,ij}}{V_{c,ij}},
\end{aligned}
\end{equation}
where $T_{c,i}$, $p_{c,i}$, and $\omega_i$ are the critical temperature, critical pressure, and acentric factor of component $i$, respectively. The critical molar volume and compressibility factor are $V_{c,i}=M_i/\rho_{c,i}$ and $Z_{c,i}=p_{c,i}V_{c,i}/(RT_{c,i})$, respectively. For $i=j$, $a_{ii}(T)=a_i(T)$.\par

The partial derivatives required to compute the thermodynamic quantities are:
\begin{align}
    \pderiv{p}{T}{V,\boldsymbol{\chi}} &= \frac{R}{V - b} - \frac{(\partial a / \partial T)_{\boldsymbol{\chi}}}{V^2 + 2Vb - b^2}, \\
    \pderiv{p}{V}{T,\boldsymbol{\chi}} &= -\frac{RT}{(V - b)^2} + \frac{2a(V + b)}{(V^2 + 2Vb - b^2)^2}, \\
    \pderiv{a}{T}{\boldsymbol{\chi}} &= \sum_{i=1}^{N}\sum_{j=1}^{N} \chi_i \chi_j \totalderiv{a_{ij}}{T}, \\
    \pderiv{^2 a}{T^2}{\boldsymbol{\chi}} &= \sum_{i=1}^{N}\sum_{j=1}^{N} \chi_i \chi_j \totalderiv{^2 a_{ij}}{T^2},
\end{align}
where the temperature derivatives of the cross-energy parameter are:
\begin{equation}
\begin{aligned}
    \totalderiv{a_{ij}}{T} &= -\frac{a_{c,ij}c_{ij}}{\sqrt{T_{c,ij}T}}
    \left[1+c_{ij}\left(1-\sqrt{T/T_{c,ij}}\right)\right], \\
    \totalderiv{^2 a_{ij}}{T^2} &= \frac{a_{c,ij}c_{ij}(1+c_{ij})}{2T\sqrt{TT_{c,ij}}}.
\end{aligned}
\end{equation}\par

Defining the integral factor $K_0$:
\begin{equation}
    K_0 = \int_{+\infty}^{V} \frac{1}{V^2 + 2bV - b^2}\,\mathrm{d}V = \frac{1}{2\sqrt{2}b}\ln\left( \frac{V + (1 - \sqrt{2})b}{V + (1 + \sqrt{2})b} \right).
    \label{eq:app_K0}
\end{equation}
Combined with the compressibility factor $Z = pV/(RT)$, the fugacity expression of component $i$ in the multicomponent P-R EoS is:
\begin{equation}
    f_i = p\chi_i \exp\left\{ \frac{b_i}{b}(Z - 1) - \ln\left(Z - \frac{bp}{RT}\right) + \frac{a}{RT}K_0\left( \frac{2\sum_{j=1}^{N}\chi_j a_{ij}}{a} - \frac{b_i}{b} \right) \right\}.
    \label{eq:app_fugacity}
\end{equation}\par

Thermodynamic quantities are obtained by combining the ideal gas values (denoted by superscript $0$) and departure functions. The specific internal energy, constant-volume specific heat, and constant-pressure specific heat of the multicomponent mixture are respectively:
\begin{align}
    e &= e^0(T, \boldsymbol{Y}) + \frac{K_0}{M}\left( a - T\pderiv{a}{T}{\boldsymbol{\chi}} \right), \\
    C_v &= C_v^0(T, \boldsymbol{Y}) - \frac{K_0}{M}T\pderiv{^2 a}{T^2}{\boldsymbol{\chi}}, \\
    C_p &= C_p^0(T, \boldsymbol{Y}) - \frac{R}{M} - \frac{K_0}{M}T\pderiv{^2 a}{T^2}{\boldsymbol{\chi}} - \frac{T}{M}\frac{(\partial p / \partial T)_{V,\boldsymbol{\chi}}^2}{(\partial p / \partial V)_{T,\boldsymbol{\chi}}},
\end{align}
where the ideal gas mixture thermodynamic quantities satisfy $e^0 = \sum_{i=1}^{N} Y_i e_i^0(T)$, $C_v^0 = \sum_{i=1}^{N} Y_i C_{v,i}^0(T)$, and $C_p^0 = \sum_{i=1}^{N} Y_i C_{p,i}^0(T)$.

\section{Three-Dimensional Multicomponent NS Equations and RFHP Evolution Equations}
\label{app:3D_NS_RFHP}
In a three-dimensional Cartesian coordinate system, using the Einstein summation convention (spatial indices $i, j, l \in \{1, 2, 3\}$), the compressible viscous real fluid NS equations for $N$ components are written as:
\begin{equation}
\begin{dcases}
    \frac{\partial \rho}{\partial t} + \frac{\partial (\rho u_j)}{\partial x_j} = 0 \\
    \frac{\partial (\rho u_i)}{\partial t} + \frac{\partial (\rho u_i u_j + p\delta_{ij})}{\partial x_j} = \frac{\partial \tau_{ij}}{\partial x_j} \\
    \frac{\partial (\rho e_t)}{\partial t} + \frac{\partial ((\rho e_t + p)u_j)}{\partial x_j} = \frac{\partial (u_i \tau_{ij} - q_j)}{\partial x_j} \\
    \frac{\partial (\rho Y_k)}{\partial t} + \frac{\partial (\rho u_j Y_k)}{\partial x_j} = -\frac{\partial J_{k,j}}{\partial x_j}, \qquad k = 1, \dots, N-1
\end{dcases}
\label{eq:app_3D_NS}
\end{equation}
where $e_t = e + u_i u_i / 2$ is the specific total energy and $Y_N = 1 - \sum_{k=1}^{N-1} Y_k$. The Newtonian viscous stress tensor $\tau_{ij}$ and total heat flux $q_j$ are respectively:
\begin{equation}
    \tau_{ij} = \mu\left( \frac{\partial u_i}{\partial x_j} + \frac{\partial u_j}{\partial x_i} - \frac{2}{3}\frac{\partial u_l}{\partial x_l}\delta_{ij} \right), \qquad q_j = -\lambda \frac{\partial T}{\partial x_j} + \sum_{k=1}^{N} h_k J_{k,j}
    \label{eq:app_3D_visc}
\end{equation}
where $h_k$ is the mass-based partial specific enthalpy of component $k$, and $J_{k,j}$ is the diffusive mass flux of component $k$ in the $x_j$-direction, satisfying the mass conservation constraint $\sum_{k=1}^{N} J_{k,j} = 0$.\par

The advection evolution equations of the RFHP auxiliary thermodynamic variables $\boldsymbol{\Phi} = (\xi, E_0, \Pi_0)^T$, thermodynamically consistent with the three-dimensional multicomponent NS equations, are:
\begin{equation}
\begin{dcases}
    \frac{\partial \xi}{\partial t} + u_j \frac{\partial \xi}{\partial x_j} = 0 \\
    \frac{\partial E_0}{\partial t} + u_j \frac{\partial E_0}{\partial x_j} = Q_d - \xi R_p \\
    \frac{\partial \Pi_0}{\partial t} + u_j \frac{\partial \Pi_0}{\partial x_j} = R_p
\end{dcases}
\label{eq:app_3D_RFHP}
\end{equation}
The internal energy heating rate $Q_d$ and non-isentropic pressure source term $R_p$ induced by viscous dissipation, heat conduction, and multicomponent diffusion are respectively:
\begin{equation}
    Q_d = \tau_{ij}\frac{\partial u_i}{\partial x_j} - \frac{\partial q_j}{\partial x_j}, \qquad R_p = \Gamma\left( Q_d + \sum_{k=1}^{N-1} \pderiv{e}{Y_k}{\rho,p,Y_{m\ne k}} \frac{\partial J_{k,j}}{\partial x_j} \right)
    \label{eq:app_3D_Qd_Rp}
\end{equation}
where $\Gamma = (\partial p / \partial e)_{\rho,\boldsymbol{Y}} / \rho$ is the thermodynamic Grüneisen coefficient of the multicomponent mixture.

\section{Discrete Formulation of the RFHP Method}
\label{app:Discrete}

\subsection{Discretization of the NS Equations and Advection Equations}
For the one-dimensional multicomponent NS equations, define the conservative variable vector $\mathbf{U} = (\rho, \rho u, \rho e_t, \rho Y)^T$, the inviscid flux vector $\mathbf{F} = (\rho u, \rho u^2 + p, (\rho e_t + p)u, \rho u Y)^T$, and the divergence vector of viscous, heat conduction, and species diffusion fluxes $\mathbf{L}_d = (0, L_d^{(2)}, L_d^{(3)}, L_d^{(4)})^T$ (corresponding to $\partial \mathbf{F}_v / \partial x$ in the main text). At cell $i$, the semi-discrete update scheme for the conservative equations is:
\begin{equation}
\frac{\mathrm{d} \mathbf{U}_i}{\mathrm{d} t} =
- \frac{1}{\Delta x_i} \left( \mathbf{F}^{\mathrm{HLLC}}_{i+\frac12} - \mathbf{F}^{\mathrm{HLLC}}_{i-\frac12} \right) + \mathbf{L}_{d,i},
\label{eq:NS_discrete}
\end{equation}
where $\mathbf{F}^{\mathrm{HLLC}}_{i+1/2}$ is the numerical flux computed by the HLLC Riemann solver \cite{Toro2009} at the cell interface, and $\mathbf{L}_{d,i}$ is discretized using second-order central differences.

For the advection equations of the thermodynamic auxiliary variables $\boldsymbol{\Phi} = (\xi, E_0, \Pi_0)^T$, the basic principle of discretization is to maintain consistency with the mass flux while incorporating the source terms $\boldsymbol{\Phi}_v = (0, Q_d - \xi R_p, R_p)^T$ induced by dissipation and diffusion. Following the finite volume formulation for conservative variables, the advection equation \eqref{eq:Dxi_DE0_DPi_ns} is equivalently rewritten into a ``flux and source'' form:
\begin{equation}
\frac{\partial \boldsymbol{\Phi}}{\partial t} + \frac{\partial (u\boldsymbol{\Phi})}{\partial x}
=
\boldsymbol{\Phi}\frac{\partial u}{\partial x} + \boldsymbol{\Phi}_v.
\label{eq:advFluxSource}
\end{equation}

At cell $i$, the semi-discrete update equation for the advection equations is:
\begin{equation}
\frac{\mathrm{d} \boldsymbol{\Phi}_i}{\mathrm{d} t} =
- \frac{1}{\Delta x_i} \left( u^{\mathrm{HLLC}}_{i+\frac12} \boldsymbol{\Phi}^{\mathrm{up}}_{i+\frac12} - u^{\mathrm{HLLC}}_{i-\frac12} \boldsymbol{\Phi}^{\mathrm{up}}_{i-\frac12} \right)
+ \frac{\boldsymbol{\Phi}_i}{\Delta x_i} \left( u^{\mathrm{HLLC}}_{i+\frac12} - u^{\mathrm{HLLC}}_{i-\frac12} \right) + \boldsymbol{\Phi}_{v,i},
\label{eq:Phi_split}
\end{equation}
where $\boldsymbol{\Phi}^{\mathrm{up}}_{i+1/2}$ takes the reconstructed upwind value at the interface determined by the sign of the HLLC mass flux:
\begin{equation}
\boldsymbol{\Phi}^{\mathrm{up}}_{i+\frac12} =
\begin{cases}
\boldsymbol{\Phi}_{L,i+\frac12}, &
(\rho u)^{\mathrm{HLLC}}_{i+\frac12} \ge 0, \\
\boldsymbol{\Phi}_{R,i+\frac12}, &
(\rho u)^{\mathrm{HLLC}}_{i+\frac12} < 0 ,
\end{cases}
\label{eq:Phi_upwind}
\end{equation}
and $u^{\mathrm{HLLC}}_{i+1/2}$ is the consistent interface velocity given by the HLLC solver:
\begin{equation}
u^{\mathrm{HLLC}}_{i+\frac12} \equiv \frac{(\rho u)^{\mathrm{HLLC}}_{i+\frac12}}{\rho^{\mathrm{up}}_{i+\frac12}},
\label{eq:u_cons_def}
\end{equation}
where $\rho^{\mathrm{up}}_{i+1/2}$ adopts the same upwind selection as $\boldsymbol{\Phi}^{\mathrm{up}}_{i+1/2}$. Similarly, the species mass flux in $\mathbf{F}^{\mathrm{HLLC}}_{i+1/2}$ is consistently defined as $(\rho u Y)^{\mathrm{HLLC}}_{i+1/2} = u^{\mathrm{HLLC}}_{i+1/2} (\rho Y)^{\mathrm{up}}_{i+1/2}$. The internal energy heating rate $Q_{d,i}$ and pressure source term $R_{p,i}$ in the source terms are computed from the components of $\mathbf{L}_{d,i}$:
\begin{equation}
Q_{d,i} = L_{d,i}^{(3)} - u_i L_{d,i}^{(2)}, \qquad
R_{p,i} = \frac{Q_{d,i} - \left(\frac{\partial e}{\partial Y}\right)_{\rho,p,i} L_{d,i}^{(4)}}{\rho_i \left(\frac{\partial e}{\partial p}\right)_{\rho,Y,i}}.
\label{eq:Qd_Rp_1d}
\end{equation}

The above scheme can be naturally extended to two-dimensional non-uniform grids without dimensional splitting. In the two-dimensional framework, the conservative variable vector is $\mathbf{U} = (\rho, \rho u, \rho v, \rho e_t, \rho Y)^T$, the inviscid fluxes in the $x$- and $y$-directions are $\mathbf{F} = (\rho u, \rho u^2 + p, \rho u v, (\rho e_t + p)u, \rho u Y)^T$ and $\mathbf{G} = (\rho v, \rho u v, \rho v^2 + p, (\rho e_t + p)v, \rho v Y)^T$, respectively, and the divergence vector of the diffusion terms is $\mathbf{L}_d = (0, L_d^{(2)}, L_d^{(3)}, L_d^{(4)}, L_d^{(5)})^T$. At cell $(i,j)$, the semi-discrete update equation is written as:
\begin{equation}
\frac{\mathrm{d} \mathbf{U}_{i,j}}{\mathrm{d} t} =
- \frac{1}{\Delta x_i} \left( \mathbf{F}^{\mathrm{HLLC}}_{i+\frac12,j} - \mathbf{F}^{\mathrm{HLLC}}_{i-\frac12,j} \right)
- \frac{1}{\Delta y_j} \left( \mathbf{G}^{\mathrm{HLLC}}_{i,j+\frac12} - \mathbf{G}^{\mathrm{HLLC}}_{i,j-\frac12} \right) + \mathbf{L}_{d,i,j}.
\label{eq:NS_discrete_2d}
\end{equation}

Correspondingly, the two-dimensional unsplit update equation for the thermodynamic auxiliary variables $\boldsymbol{\Phi}$ simultaneously incorporates the advection terms, velocity divergence terms, and thermodynamic source terms from both spatial directions:
\begin{equation}
\begin{aligned}
\frac{\mathrm{d} \boldsymbol{\Phi}_{i,j}}{\mathrm{d} t} =
&- \frac{1}{\Delta x_i} \left( u^{\mathrm{HLLC}}_{i+\frac12,j} \boldsymbol{\Phi}^{x,\mathrm{up}}_{i+\frac12,j} - u^{\mathrm{HLLC}}_{i-\frac12,j} \boldsymbol{\Phi}^{x,\mathrm{up}}_{i-\frac12,j} \right) \\
&- \frac{1}{\Delta y_j} \left( v^{\mathrm{HLLC}}_{i,j+\frac12} \boldsymbol{\Phi}^{y,\mathrm{up}}_{i,j+\frac12} - v^{\mathrm{HLLC}}_{i,j-\frac12} \boldsymbol{\Phi}^{y,\mathrm{up}}_{i,j-\frac12} \right) \\
&+ \frac{\boldsymbol{\Phi}_{i,j}}{\Delta x_i} \left( u^{\mathrm{HLLC}}_{i+\frac12,j} - u^{\mathrm{HLLC}}_{i-\frac12,j} \right)
+ \frac{\boldsymbol{\Phi}_{i,j}}{\Delta y_j} \left( v^{\mathrm{HLLC}}_{i,j+\frac12} - v^{\mathrm{HLLC}}_{i,j-\frac12} \right) + \boldsymbol{\Phi}_{v,i,j},
\end{aligned}
\label{eq:Phi_discrete_2d}
\end{equation}
where $\boldsymbol{\Phi}_{v,i,j} = (0, Q_{d,i,j} - \xi_{i,j} R_{p,i,j}, R_{p,i,j})^T$, and the internal energy heating rate and pressure source term are respectively:
\begin{equation}
Q_{d,i,j} = L_{d,i,j}^{(4)} - u_{i,j} L_{d,i,j}^{(2)} - v_{i,j} L_{d,i,j}^{(3)}, \qquad
R_{p,i,j} = \frac{Q_{d,i,j} - \left(\frac{\partial e}{\partial Y}\right)_{\rho,p,i,j} L_{d,i,j}^{(5)}}{\rho_{i,j} \left(\frac{\partial e}{\partial p}\right)_{\rho,Y,i,j}}.
\label{eq:Qd_Rp_2d}
\end{equation}

It is worth mentioning that within the VLE framework, the internal energy derivatives in the above two source terms $Q_d, R_p$ are already calculated when solving for the speed of sound. Therefore, the relevant derivatives and viscous flux residuals can be directly extracted and algebraically combined via Eq. \eqref{eq:Qd_Rp_2d}, without repeatedly solving for the derivatives or viscous fluxes.

\subsection{Second-Order Reconstruction}
\label{appsub:high}
To achieve high-order spatial accuracy without generating spurious oscillations, we employ characteristic reconstruction based on the primitive variables $\mathbf{W} = (\rho, u_n, u_t, p, \xi, E_0, \Pi_0)^T$. At each cell interface, the local frozen acoustic speed squared $c^2$ and impedance $\hat{Z}$ are computed with the arithmetic average of the adjacent cell states:
\begin{equation}
c^2 = \frac{p_{\mathrm{avg}}(1 + \xi_{\mathrm{avg}}) + E_{0,\mathrm{avg}}}{\rho_{\mathrm{avg}}\xi_{\mathrm{avg}}}, \quad \hat{Z} = \rho_{\mathrm{avg}} \sqrt{c^2},
\label{eq:acoustic_scale}
\end{equation}

The local states are projected onto the characteristic space to obtain the characteristic variable vector:
\begin{equation}
\mathcal{W} = \left( \rho - \frac{p}{c^2}, \xi, E_0, \Pi_0, u_t, \frac{p + \hat{Z} u_n}{2}, \frac{p - \hat{Z} u_n}{2} \right)^T.
\label{eq:char_project}
\end{equation}

In this paper, standard MUSCL reconstruction \cite{vanLeer1979,Sweby1984} is applied component-wise to $\mathcal{W}$ to obtain the reconstructed left and right characteristic states, $\hat{\mathcal{W}}_L$ and $\hat{\mathcal{W}}_R$. Finally, the physical primitive variables $\mathbf{W}_{L/R}$ at the cell interfaces are recovered by:
\begin{equation}
\begin{aligned}
&p = \hat{\gamma}^{(6)} + \hat{\gamma}^{(7)}, \quad u_n = \frac{\hat{\gamma}^{(6)} - \hat{\gamma}^{(7)}}{\hat{Z}}, \quad u_t = \hat{\gamma}^{(5)}, \\
&\rho = \hat{\gamma}^{(1)} + \frac{p}{c^2}, \quad \xi = \hat{\gamma}^{(2)}, \quad E_0 = \hat{\gamma}^{(3)}, \quad \Pi_0 = \hat{\gamma}^{(4)},
\end{aligned}
\label{eq:inverse_char}
\end{equation}
where $\hat{\gamma}^{(m)}$ denotes the $m$-th component of the reconstructed characteristic vector $\hat{\mathcal{W}}$.

\section{Thermophysical Parameters}
\label{app:dodecane}
Calculating the saturation properties of $n$-dodecane and nitrogen using the P-R EoS requires the following parameters:
\begin{table}[H]
    \centering
    \caption{Thermophysical parameters of $n$-dodecane and $\mathrm{N_2}$}
    \label{tab:dodecane1}
    \begin{tabular}{cccccc}
        \toprule
          component & $M$ ($\mathrm{kg\,kmol^{-1}}$) & $\omega$ & $T_c$ (K) & $\rho_c$ ($\mathrm{kg\,m^{-3}}$) & $p_c$ (MPa) \\
        \midrule
        $n$-dodecane & 170.33& 0.574 & 658.1 & 226.6 & 1.817\\
        $\mathrm{N_2}$ & 28.01& 0.0372 & 126.19 & 313.3 & 3.396\\
        \bottomrule
    \end{tabular}
\end{table}
The ideal gas constant-volume specific heat and internal energy of component $i$ are given by \cite{GuardoneArgrow2005}:
\begin{equation}
    C_{v,i}^0(T)=C_{v,i}^c\left(\frac{T}{T_{c,i}}\right)^{n_i},  \quad   e_i^0(T)=e_{\mathrm{ref},i}+
    \frac{C_{v,i}^c T_{c,i}}{n_i+1}
    \left(\left(\frac{T}{T_{c,i}}\right)^{n_i+1}-1\right),
\label{eq:app_ideal_energy}
\end{equation}
where $C_{v,i}^c$ and $e_{\mathrm{ref},i}$ are the ideal gas constant-volume specific heat and internal energy of component $i$ at $T = T_{c,i}$, respectively, whose values are given in Table \ref{tab:dodecane2}.

\begin{table}[h]
    \centering
    \caption{The parameters of the energy and entropy model}
    \label{tab:dodecane2}
    \begin{tabular}{ccccc}
        \toprule
          component &$C_{v,i}^c$ ($\mathrm{J\, kg^{-1}\,K^{-1}}$) & $n $ & $e_\mathrm{ref}$ ($\mathrm{J\, kg^{-1}}$)  \\
        \midrule
        $n$-dodecane &$2.970 \times 10^3$& 0.6129 & $2 \times 10^6$ \\
        $\mathrm{N_2}$ &$7.435 \times 10^2$& 0.0865 & $2 \times 10^6$ \\
        \bottomrule
    \end{tabular}
\end{table}\par

\section{MATLAB Program for the RFHP Method}
\label{app:code}
To assist readers in understanding the implementation of the RFHP method, this paper provides the MATLAB code of RFHP for the one-dimensional Euler equations at https://github.com/boss-monkey/RFHP. The implementations of RFQC, DF, and PB are also provided in this code, which can accurately reproduce the one-dimensional Euler equation test cases in this paper.

\section*{Acknowledgements}
The authors acknowledge the support of the National Natural Science Foundation of China (Grant Nos. 12525202, 12672312 and 52371330).

\end{document}